\documentclass[11pt]{article}

\usepackage[letterpaper,margin=1in]{geometry}
\usepackage{amsmath,amssymb,amsthm,mathtools}
\usepackage{aliascnt}
\usepackage{bm}
\usepackage{enumitem}
\usepackage{microtype}
\usepackage{tabularx}
\usepackage{booktabs}
\usepackage{float}
\usepackage{xcolor}
\usepackage{graphicx}
\usepackage{tikz}
\usetikzlibrary{arrows.meta,positioning,shapes.multipart,shapes.geometric,backgrounds,calc}
\usepackage{hyperref}
\usepackage[nameinlink,capitalize]{cleveref}
\usepackage[normalem]{ulem}

\definecolor{linkblue}{HTML}{1A5FB4}
\definecolor{citegreen}{HTML}{237A3B}
\hypersetup{
  colorlinks=true,
  linkcolor=linkblue,
  citecolor=citegreen,
  urlcolor=linkblue,
  pdftitle={On the Complexity of Low-Depth Total Search Problems},
  pdfauthor={Zihao Liao, Katerina Sotiraki, and Manolis Zampetakis}
}

\newtheorem{theorem}{Theorem}[section]
\newaliascnt{lemma}{theorem}
\newtheorem{lemma}[lemma]{Lemma}
\aliascntresetthe{lemma}
\newaliascnt{proposition}{theorem}

\aliascntresetthe{proposition}
\newaliascnt{corollary}{theorem}

\aliascntresetthe{corollary}
\newaliascnt{claim}{theorem}

\aliascntresetthe{claim}
\theoremstyle{definition}
\newaliascnt{definition}{theorem}
\newtheorem{definition}[definition]{Definition}
\aliascntresetthe{definition}
\newaliascnt{problem}{theorem}

\aliascntresetthe{problem}
\theoremstyle{remark}
\newaliascnt{remark}{theorem}

\aliascntresetthe{remark}

\newcommand{\TFNP}{\mathsf{TFNP}}
\newcommand{\PPP}{\mathsf{PPP}}
\newcommand{\PEPP}{\mathsf{PEPP}}
\newcommand{\PWPP}{\mathsf{PWPP}}
\newcommand{\PPA}{\mathsf{PPA}}
\newcommand{\PPAD}{\mathsf{PPAD}}
\newcommand{\PLS}{\mathsf{PLS}}
\newcommand{\CLS}{\mathsf{CLS}}
\newcommand{\FP}{\mathsf{FP}}

\newcommand{\ACzero}{\mathsf{AC}^{0}}
\newcommand{\NCzero}{\mathsf{NC}^{0}}

\newcommand{\pigeon}{\mathsf{PIGEON}}
\newcommand{\collision}{\mathsf{COLLISION}}
\newcommand{\emptyph}{\mathsf{EMPTY}}
\newcommand{\lossy}{\mathsf{LOSSY}}
\newcommand{\lonely}{\mathsf{LONELY}}
\newcommand{\emptyP}{\mathsf{EMPTY}}

\newcommand{\eol}{\mathsf{END\text{-}OF\text{-}LINE}}
\newcommand{\eolxor}{\mathsf{EXACT\text{-}EOL}}
\newcommand{\localeol}{\mathsf{LOCAL\text{-}EOL}}
\newcommand{\leaf}{\mathsf{LEAF}}
\newcommand{\localleaf}{\mathsf{LOCAL\text{-}LEAF}}
\newcommand{\iter}{\mathsf{ITER}}
\newcommand{\localopt}{\mathsf{LOCALOPT}}
\newcommand{\eopl}{\mathsf{EOPL}}

\newcommand{\Supp}{\operatorname{Supp}}
\newcommand{\supp}{\operatorname{supp}}
\newcommand{\loc}{\operatorname{loc}}
\newcommand{\id}{\operatorname{id}}
\newcommand{\poly}{\operatorname{poly}}

\newcommand{\xor}{\mathbin{\oplus}}

\ifdefined\romanenumerate\else
  \newenvironment{romanenumerate}
    {\begin{enumerate}[label=(\roman*)]}
    {\end{enumerate}}
\fi

\crefname{theorem}{theorem}{theorems}
\Crefname{theorem}{Theorem}{Theorems}
\crefname{lemma}{lemma}{lemmas}
\Crefname{lemma}{Lemma}{Lemmas}
\crefname{proposition}{proposition}{propositions}
\Crefname{proposition}{Proposition}{Propositions}
\crefname{corollary}{corollary}{corollaries}
\Crefname{corollary}{Corollary}{Corollaries}
\crefname{definition}{definition}{definitions}
\Crefname{definition}{Definition}{Definitions}
\crefname{problem}{problem}{problems}
\Crefname{problem}{Problem}{Problems}
\crefname{claim}{claim}{claims}
\Crefname{claim}{Claim}{Claims}

\setlist[itemize]{leftmargin=*,topsep=3pt,itemsep=2pt}
\setlist[enumerate]{leftmargin=*,topsep=3pt,itemsep=2pt}
\newcolumntype{Y}{>{\raggedright\arraybackslash}X}

\title{On the Complexity of Low-Depth Total Search Problems}
\author{%
  Zihao Liao\textsuperscript{1}, Katerina Sotiraki\textsuperscript{1},
  and Manolis Zampetakis\textsuperscript{1}\\[0.7em]
  {\normalsize \textsuperscript{1}Yale University}\\
  {\small\texttt{\{zihao.liao, katerina.sotiraki, manolis.zampetakis\}@yale.edu}}%
}
\date{\today}

\begin{document}
\maketitle

\begin{abstract}

The standard complexity classes of total search problems are defined through canonical problems whose inputs contain Boolean circuits. We study how the complexity of these problems changes when the circuits are restricted to low-depth classes, focusing on  $\mathsf{AC}^0$ circuits and $\mathsf{NC}^0$ circuits. Special cases of this question have appeared in several settings~\cite{Rubinstein16,GoosKSZ20,RSW22,GLW22,GGNS23,ST26},  motivated by applications ranging from equilibrium computation to explicit constructions and circuit lower bounds.

We show that two complete problems for the same class can behave differently. 
Our main results, grouped by the principle that guarantees totality, are as follows.

\begin{enumerate}

    \item \textbf{Parity principles.} For \(\PPA\), \(\lonely\) for circuits with constant locality is polynomial-time solvable, whereas the corresponding restriction of \(\leaf\) remains \(\PPA\)-complete. For \(\PPAD\), the usual formulation of \(\eol\) for circuits with constant locality becomes easy, whereas the version that asks specifically for a source or sink remains \(\PPAD\)-complete.

    \item \textbf{Local search.} We prove that \(\iter\) for circuits with constant locality becomes easy, whereas for $\ACzero$ circuits it remains $\PLS$-complete. Similarly, $\eopl$ for circuits with constant locality becomes easy, but for $\ACzero$ circuits it remains $\CLS$-complete. In contrast, \(\localopt\) remains \(\PLS\)-complete even when both its successor and potential circuits have locality at most four.

    \item \textbf{Pigeonhole principles.} We prove that $\mathsf{PIGEON}$ remains $\mathsf{PPP}$-complete, and that $\mathsf{EMPTY}$ remains $\mathsf{PEPP}$-complete, even when every output bit of the circuit depends on at most four input bits.   In contrast, the compression problem $\mathsf{LOSSY}$ becomes deterministically solvable in polynomial time under every constant locality bound.
    
\end{enumerate}

\end{abstract}

\section{Introduction}
\label{sec:introduction}

Understanding the complexity of \emph{total search problems}, i.e., search problems for which every instance is guaranteed to have a solution, has been a central theme in complexity theory for several decades. The total problems whose solutions are efficiently verifiable form the class $\mathsf{TFNP}$~\cite{MP91}. This class and its subclasses now organize a remarkably broad collection of computational phenomena, including equilibrium computation in games and markets~\cite{daskalakis2009complexity,Rubinstein16}, cryptographic constructions~\cite{BitanskyPR,SotirakiZZ18,KomargodskiNY,ChoudhuriHKPR}, discrete and continuous optimization~\cite{DaskalakisP11,FGHS23,hollender2024computational}, and problems arising in machine learning~\cite{daskalakis2021complexity,daskalakis2023complexity,jin2023complexity,bernasconi2026complexity}.

The organizing principle introduced in the foundational work on total search~\cite{JohnsonPY88,Papadimitriou94} is to classify problems according to the mathematical argument that certifies the existence of a solution. Thus $\mathsf{PPP}$ is governed by the pigeonhole principle, $\mathsf{PPA}$ and $\mathsf{PPAD}$ by parity arguments in undirected and directed graphs, and $\mathsf{PLS}$ by the existence of a local optimum.
Boolean circuits play a special role in this landscape. The canonical problems defining the major total-search classes typically receive Boolean circuits as input, and those circuits succinctly describe an exponentially large combinatorial object. 

This makes circuit complexity a natural lens through which to examine total search. Restricting a circuit to small depth limits the amount of sequential computation that it can perform; requiring constant locality further restricts the computation, since every output bit may depend only on constantly many input bits. Such restrictions have been exceptionally fruitful elsewhere in complexity theory, from lower bounds against $\mathsf{AC}^0$~\cite{furst1984parity,hastad1986almost} to the study of highly parallel computation~\cite{pippenger1979simultaneous}. 

In this paper, we ask how much of the hardness remains when the circuits themselves are very simple:
\begin{quote}
\emph{What is the complexity of the canonical total-search problems when the input circuits belong to $\ACzero$ or $\NCzero$?}
\end{quote}

We call the former set circuits with \emph{constant depth}, whereas we call the latter set circuits with \emph{constant locality}.

\subsection{Overview of Results}

We organize our results into two theorems.
\begin{itemize}
\item The first concerns canonical problems arising from parity and local-search arguments. We show that imposing constraints on the circuits can affect very differently problems whose unconstrained versions are complete for the same class. 

\item The second theorem concerns problems based on the pigeonhole principle and establishes hardness for low-depth restrictions of their canonical complete problems.
\end{itemize}

More precisely in the first theorem we start with the class $\PPA$ we explore the behavior of the two complete problems: \(\lonely\) which asks for a vertex that is unmatched in an implicitly represented matching over an odd number of vertices, and \(\leaf\) which asks for a degree-one vertex in an implicitly represented graph of maximum degree two. 

Then, for the class $\PPAD$, we consider two versions of \(\eol\). Both are specified by predecessor and successor circuits describing a directed graph of maximum indegree and outdegree one, but they differ in how isolated vertices are treated: the permissive formulation, which is the classical one, accepts isolated vertices as valid solutions, while in the other one must find an actual source or sink of the induced graph. 

For the class \(\PLS\), we consider the canonical complete problems $\iter$ and $\localopt$. Both \(\iter\) and \(\localopt\) ask for a local optimum, but their representations are different. In \(\iter\), a single circuit specifies the iteration rule, whereas \(\localopt\) separately specifies a successor circuit, which proposes the next state, and a potential circuit, which assigns a potential value to each state. 

Finally, for the class \(\CLS\), we consider its canonical complete problem \(\eopl\), which augments End-of-Line with a potential and asks for an End-of-Line solution or a transition on which the potential fails to increase.

\begin{theorem}[informal]
\label{thm:informal-separation}
For circuits of constant locality \emph{($\NCzero$)}: 
\begin{romanenumerate}
\item \(\lonely\) is solvable in polynomial-time, whereas \(\leaf\) remains \(\PPA\)-complete.
\item the usual permissive version of \(\eol\) is polynomial-time solvable, whereas the strict version remains \(\PPAD\)-complete.
\item \(\iter\) is polynomial-time solvable, whereas \(\localopt\) remains \(\PLS\)-complete\footnote{Although Scheder and Tantow already established \(\PLS\)-completeness for lexicographic Max-4-SAT, whose potential records clause satisfaction in priority order and has constant locality~\cite{ST26}, their result does not automatically yield a successor circuit of constant locality that selects an improving move. Each fixed flip has locality one, but selecting an improving flip among all available moves need not preserve constant locality.}.
\item $\eopl$ is polynomial-time solvable.
\end{romanenumerate}

For circuits of constant depth \emph{($\ACzero$)}, $\iter$ and $\eopl$ remain $\PLS$-complete and $\CLS$-complete respectively.

\end{theorem}

\begin{figure}[H]
\centering
\includegraphics[scale=0.3]{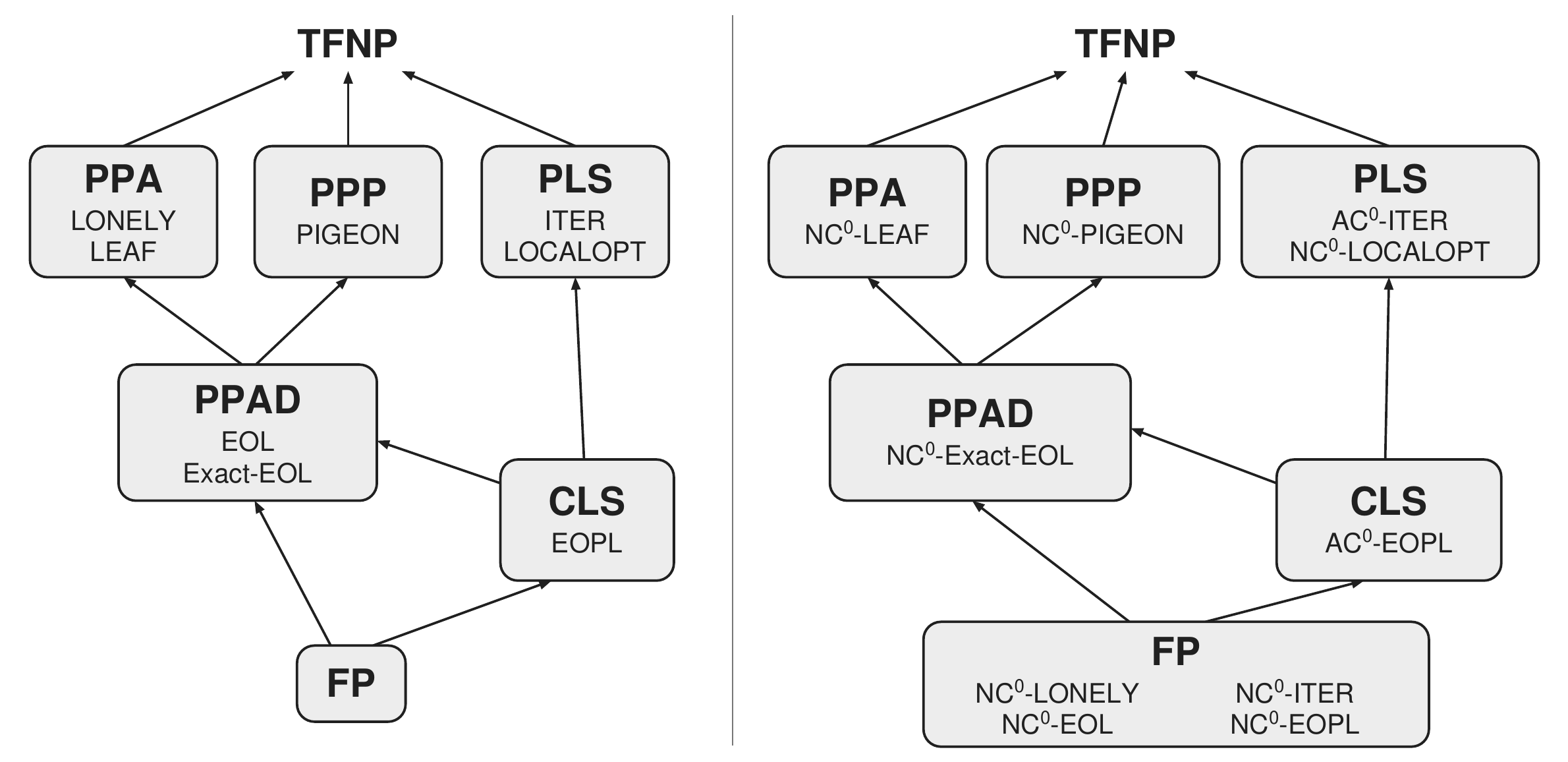}
\caption{The relevant $\TFNP$ containments before and after imposing low-depth restrictions. Arrows point from subclasses to superclasses. On the right side, problems displayed in a class box remain complete for that class, while the problems in the \(\FP\) box are polynomial-time solvable. Here \(\mathsf{EOL}\) denotes the permissive formulation.}
\label{fig:main-separation}
\end{figure}

The pigeonhole classes exhibit a different behavior. \(\pigeon\), the canonical complete problem for \(\PPP\), remains hard even at very small locality. We observe that \(\collision\) for constant-depth circuits reduces to \(\collision\) for locality-\(4\) circuits but whether \(\collision\) for constant-depth circuits is \(\PWPP\)-complete remains open. We further show that \(\emptyP\), the canonical complete problem for \(\PEPP\), remains hard under constant locality. On the other hand, locality does change the complexity of \(\lossy\): given a compressing circuit \(C\) and an expanding circuit \(D\), the problem asks for an \(x\) with \(D(C(x))\neq x\), and we give a deterministic polynomial-time algorithm when both circuits have constant locality.

\begin{theorem}[informal]
\label{thm:informal-pigeon}
The following statements hold.
\begin{romanenumerate}
\item \(\pigeon\) remains \(\PPP\)-complete even when every output bit depends on at most four inputs. \item $\emptyP$  remains \(\PEPP\)-complete even when every output bit depends on at most four inputs.
\item \(\collision\) for a constant depth circuit reduces to an instance with a circuit of locality four. 
\item \(\lossy\) for circuits of constant locality solvable in deterministic polynomial-time.
\end{romanenumerate}
\end{theorem}

\Cref{fig:main-separation} illustrates selected low-depth results in the $\TFNP$ class diagram. \Cref{tab:results} lists all our main results and points to their formal statements.

\begin{table}[H]
\centering
\caption{The main results and the locations of their formal statements.}
\label{tab:results}
\footnotesize
\renewcommand{\arraystretch}{1.13}
\begin{tabularx}{\textwidth}{@{}l l Y l@{}}
\toprule
\textbf{Class} & \textbf{Problem} & \textbf{Result} & \textbf{Statement} \\
\midrule
\(\PPA\) & \(\lonely\) & in \(\FP\) for every constant locality & \Cref{thm:local-lonely} \\
\(\PPA\) & \(\leaf\) & \(\PPA\)-complete at a fixed locality & \Cref{thm:leaf-no-return-main} \\
\(\PPAD\) &  \(\eol\) & in \(\FP\) for every constant locality & \Cref{thm:local-eol-easy} \\
\(\PPAD\) & \(\eolxor\) & \(\PPAD\)-complete at a fixed locality & \Cref{thm:local-exact-eol} \\
\(\PLS\) & \(\iter\) & in \(\FP\) for every constant locality; \(\PLS\)-complete for fixed-depth instances  & \Cref{thm:iter-local,thm:iter-ac0} \\
\(\PLS\) & \(\localopt\) & \(\PLS\)-complete at locality four & \Cref{thm:local-localopt} \\
\(\CLS\) & \(\eopl\) & in \(\FP\) for every constant locality; \(\CLS\)-complete for fixed-depth instances & \Cref{cor:eopl-local,thm:eopl-ac0} \\
\addlinespace[2pt]
\(\PPP\) & \(\pigeon\) & \(\PPP\)-complete at locality four  & \Cref{lem:pigeon-ac0,lem:pigeon-nc0} \\
\(\PWPP\) & \(\collision\) & constant depth reduces to locality four & \Cref{lem:collision-nc0} \\
\(\PEPP\) & \(\emptyph\) & \(\PEPP\)-complete at locality four  & \Cref{lem:empty-ac0,lem:empty-nc0} \\
-- & \(\lossy\) & in \(\FP\) for every constant locality & \Cref{thm:lossy-local} \\
\bottomrule
\end{tabularx}
\end{table}

\subsection{Overview of Techniques}
Our results are organized around two complementary questions. On the algorithmic side, we ask when constant locality makes a solution easily detectable. On the hardness side, we ask how we can encode an arbitrary-depth computation into one that is represented by constant depth without allowing  new solutions that do not correspond to solutions of the original computation. We develop two main reusable techniques for these tasks.
\smallskip

\noindent \textbf{Local identity testing.}
For a locality-\(k\) map \(F\), whether \(F_i(x)\ne x_i\) depends on at most \(k+1\) input coordinates. We can therefore search for an $x$  such that $F(x) \neq x$ one output coordinate at a time. 
We call this tool \emph{local identity testing}.
This technique plays a role in all our polynomial-time algorithms as described below.

\noindent \textbf{Local computation traces.} 
A recurring ingredient in our hardness reductions is the transformation of an arbitrary-depth circuit into one with constant depth.  We call this tool \emph{local computation trace}, because it reduces  the circuit's depth using its computation trace. This technique can be viewed as a generalization of the local-computation transformation used in \cite{Rubinstein16}.

We first transform the circuit by augmenting its input and output with a state of size equal to the trace of its evaluation. Next, we observe that the trace can be decomposed into elementary steps (e.g., the evaluation of each single gate), whose validity can be checked by a constant depth circuit. The new circuit then encodes the evaluation of one such step. In other words, given as input a partial computation trace, the new circuit outputs a trace which includes one more elementary step.  Note that the validity of the entire computation trace so far can also be verified in $\ACzero$ by checking all local constraints in parallel and taking their conjunction. Finally, if the input to the new circuit contains the complete computation trace of the original circuit, then the new output encodes the output of the original circuit. 

\medskip
With these two ingredients in place, we can now provide a brief summary of our proofs. 

\subsubsection{Polynomial-time Algorithms} For \(\eol\),  \(\eopl\), and \(\lossy\), we observe that a solution is an $x$ such that $C(x) \neq x$ for some circuit $C$. Hence, we can directly use local identity testing to find such a solution. 

The algorithm for \(\iter\) uses the local identity testing to construct the largest nonfixed point. Because of its maximality, this point has to be a solution.  For \(\lonely\), we identify an input that affects a constant number of outputs. This specifies a constant size $\lonely$ instance, which we can solve using local identity testing. Finally, we can extend the solution of the small instance to one for the original instance.

\subsubsection{Hardness Results}
For endpoint problems, we observe that our algorithms rely heavily on the fact that the solution condition asks for a non-fixed point. In contrast, the solution conditions for $\eolxor$ and $\leaf$ have extra constraints of the form $C(x) = x$. In our hardness results, we exploit these conditions. For $\eolxor$, our starting point is a reduction from \cite{Rubinstein16} which shows that an instance with $\NCzero$ constraints of the form $F_1(x) \neq x$ and $\ACzero$ constraints of the form $F_2(x) = x$ remains $\PPAD$ complete; this reduction uses local computation traces. In our proof, we show how to describe the fixed point constraints using constant locality circuits.  
 For \(\leaf\), we follow a similar blueprint. We first extend local computation traces to show that a version with $\NCzero$ constraints of the form $F_1(x) \neq x$ and $\ACzero$ constraints of the form $F_2(x) = x$ remains $\PPA$ complete; then we show how to describe the fixed-point constraints with constant locality circuits.

We additionally show that $\iter$ remains $\PLS$-complete for constant depth circuits using local computation traces that preserve the non-decreasing property of the potential function. Similarly, we use local computation traces to show that constant-depth $\eopl$ remains $\CLS$-complete. For \(\localopt\), we impose constant locality on both the successor and potential circuits and prove \(\PLS\)-completeness. To obtain a single successor circuit and a potential circuit both of locality at most four, we use a unary progress counter, consisting of an initial block of ones followed by zeros, and a lexicographically ordered potential, in which earlier bits take priority, to rule out incomplete or inconsistent computation traces as solutions. Here, local computation traces yield \(\NCzero\) circuits directly, because the consistency checks appear as separate coordinates of the potential and do not need to be combined into a global conjunction.

For the pigeonhole problems, we combine the local computation traces with perfect randomized encodings~\cite{ApplebaumIK06,RSW22}. The local computation trace construction first converts an arbitrary circuit into a constant-depth circuit while preserving the relevant solutions. A perfect randomized encoding then reduces constant depth to locality four. Different problems require  these transformations to preserve different properties: collisions in $\collision$, the distinguished zero output in \(\pigeon\), and empty-image solutions in \(\emptyP\).

\subsection{Related Work}

The study of total search was initiated by Megiddo and
Papadimitriou~\cite{MP91}. Johnson, Papadimitriou, and Yannakakis introduced
\(\PLS\) to capture the complexity of finding locally optimal
solutions~\cite{JohnsonPY88}, and Papadimitriou introduced \(\PPP\), \(\PPA\),
and \(\PPAD\) through canonical mathematical principles guaranteeing the
existence of a solution~\cite{Papadimitriou94}. Beame, Cook, Edmonds,
Impagliazzo, and Pitassi  established, among other results, the standard equivalence
between \(\lonely\) and \(\leaf\)~\cite{BEAME19983}.

Several further classes were subsequently introduced to capture related
totality principles. The weak pigeonhole principle gives rise to
\(\PWPP\), whose canonical problem \(\collision\) asks for a collision in a
compressing map~\cite{Jerabek16}. Kleinberg, Korten, Mitropolsky, and
Papadimitriou introduced \(\PEPP\), based on the dual empty-pigeonhole
principle, together with its canonical problem \(\emptyP\)~\cite{KKMP21}. A closely related search principle is
\(\lossy\), in which one is given a compressing map and a
decompressing map and must find an input that is not recovered correctly by
their composition. This problem has also been studied
from the perspective of derandomization and time-space
tradeoffs~\cite{Jerabek07wphp,Jerabek07approx,Korten22}. On the local-search
side, Daskalakis and Papadimitriou introduced \(\CLS\)~\cite{DaskalakisP11},
while Fearnley, Gordon, Mehta, and Savani introduced \(\eopl\) and its
unique-solution variant~\cite{FearnleyGMS20}. Fearnley, Goldberg, Hollender,
and Savani later proved that $\CLS=\PPAD\cap\PLS$, 
through the complexity of computing stationary points~\cite{FGHS23}, and
G{\"o}{\"o}s et al.\ subsequently obtained the combinatorial characterization
$    \eopl=\PPAD\cap\PLS$
~\cite{GoosHJMPRT24}.

These classes capture a broad range of computational problems. Consensus
halving and several related fair-division problems are complete for
\(\PPA\)~\cite{FilosRatsikasGoldberg18}. The computation of Nash equilibria
is complete for \(\PPAD\)~\cite{daskalakis2009complexity}, and a large family
of local optimization problems motivates \(\PLS\)~\cite{JohnsonPY88}.
\(\CLS\) captures continuous local-search problems arising, for example, in
the computation of stationary points and related problems in continuous
optimization~\cite{DaskalakisP11,FGHS23,hollender2024computational}. The pigeonhole classes have particularly strong connections to cryptography. Already in the original work introducing \(\PPP\), Papadimitriou observed that polynomial-time algorithms for \(\PPP\) would rule out one-way permutations~\cite{Papadimitriou94}. Subsequent work developed this connection further, relating \(\PPP\) to collision-resistant hashing, lattice problems, and discrete logarithms, and establishing natural \(\PPP\)-complete problems motivated by cryptography~\cite{SotirakiZZ18}. Pigeonhole classes are also closely connected to explicit constructions and derandomization. In particular, empty-pigeonhole and range-avoidance problems provide a search formulation of the task of finding strings outside the image of succinctly represented functions~\cite{KKMP21,Korten22}.

Local and low-complexity descriptions of total-search instances have appeared in several settings. Rubinstein's reduction for approximate Nash equilibrium represents a circuit computation by a path of partial evaluations whose successor and predecessor maps are locally computable~\cite{Rubinstein16}. On the \(\PLS\) side, Scheder and Tantow proved that lexicographic Max-4-SAT remains \(\PLS\)-complete under single-variable flips even when each bit of its lexicographic potential depends on at most four variables~\cite{ST26}. In cryptography, Applebaum, Ishai, and Kushilevitz showed that randomized encodings can place general cryptographic computations in \(\NCzero\)~\cite{ApplebaumIK06}, and Ren, Santhanam, and Wang later used perfect randomized encodings to reduce fixed log-depth range-avoidance instances to constant-locality ones~\cite{RSW22}. Subsequent work has developed the complexity of low-depth range avoidance and its connections to pseudorandomness, circuit lower bounds, and derandomization~\cite{GLW22,GGNS23,Korten22,PyneRZ23,LiPT24,CookLMP25,FlemingEtAl26}. Related low-complexity existence principles have also been studied in bounded arithmetic and proof complexity: Morioka connected search classes with bounded-arithmetic definability~\cite{Morioka01}, Je\v{r}\'abek studied weak and dual weak pigeonhole principles, approximate counting, and randomized computation~\cite{Jerabek07approx,Jerabek07wphp}, and \cite{GoosKSZ20} investigated modulo-counting arguments and the Chevalley--Warning theorem over constant-depth arithmetic formulas.

\section{Preliminaries}
\label{sec:preliminaries}

We first describe the circuit model and notation used throughout the paper. We then recall the definition for search reductions.

\subsection{Notation} We write \([n]=\{1,\ldots,n\}\). For \(x\in\{0,1\}^n\), let \(\supp(x):=\{i:x_i=1\}\), and let \(\lVert x\rVert_0:=|\supp(x)|\). For a circuit $C$, we denote by $
|C|$ the size of the circuit. For a set $I \subseteq [m]$ and a function $F:\{0,1\}^n \rightarrow \{0,1\}^m$, we denote by $F_I(x)$ the mapping $f:I \rightarrow\{0,1\}$ such that $f(i) = F_i(x)$.

 For \(I \subseteq [n]\), we write \(\{0,1\}^I\) for the set of assignments
\(a : I \to \{0,1\}\). For \(a \in \{0,1\}^I\), let
\(\bar a \in \{0,1\}^n\) denote its zero extension, defined by
\[
\bar a_i =
\begin{cases}
a_i, & i \in I,\\
0, & i \notin I.
\end{cases}
\]
When there is no ambiguity, we identify \(a\) with its zero extension and,
for a circuit \(C : \{0,1\}^n \to \{0,1\}^m\), write \(C(a)\) for
\(C(\bar a)\). 

\medskip
\subsection{Circuit Classes and Locality.}  The class \(\ACzero_d\) consists of polynomial-size circuits of depth at most $d$ with unbounded-fan-in AND and OR gates and unary NOT gates. We write \(\ACzero\) when the depth is bounded by an absolute constant.

In a circuit \(C\), let $\operatorname{dep}_C(i)$ be the set of $j \in [n]$ for which there is a directed path from the $j$th input node to the $i$th output node. A circuit \(C:\{0,1\}^n\to\{0,1\}^m\) has \emph{ locality at most \(k\)} if
\[
\max_{i\in[m]}|\operatorname{dep}_C(i)|\le k.
\]
 Thus every output bit depends on at most \(k\) input bits. We denote this circuit class by \(\NCzero_k\).

Indeed, if every output bit depends on at most \(k=O(1)\) input bits, then that output can be computed by a constant-size circuit obtained from its truth table. Conversely, in a bounded-fan-in constant-depth circuit, the backward cone of every output contains only constantly many input bits. We therefore use “constant locality” and \(\NCzero\) interchangeably \footnote{We assume that the input bits on which each output depends are explicit in the circuit representation. Since each output depends on only constantly many inputs, we may replace its computation by the corresponding truth table. Thus, even if the supplied circuit has larger depth, it admits an equivalent constant-locality representation.}.

We use the following simple facts for circuit locality. If \(F\) has locality \(a\) and \(G\) has locality \(b\), then \(F\circ G\) has locality at most \(ab\). Conjugating a map by XOR with a fixed string preserves locality. 

For a named circuit problem \(\Pi\), the notation \(\NCzero_k\)-\(\Pi\) means that every circuit in the instance has locality at most \(k\). Similarly, \(\ACzero_d\)-\(\Pi\) restricts every circuit in the instance to depth at most \(d\).

\subsection{Total Search}
A search problem is a polynomially balanced binary relation \(R\subseteq\{0,1\}^*\times\{0,1\}^*\). On input \(I\), the task is to output \(y\) with \((I,y)\in R\). The problem is total if every input has a solution. The class \(\TFNP\) consists of total search problems whose solution relation is decidable in polynomial time~\cite{MP91}. We write \(\FP\) for search problems solvable by a deterministic polynomial-time algorithm. The subclasses of $\TFNP$ that we consider are defined by complete problems associated with different totality principles. We recall each complete problem when it first appears.

A polynomial-time many-one reduction from a search problem \(A\) to a search problem \(B\) consists of a polynomial-time instance map and a polynomial-time decoder that transforms every solution of the target instance into a solution of the source instance. We use the term Karp reduction for this notion.

\section{Parity Arguments}
\label{sec:parity}

Parity is one of the basic mathematical sources of totality. In every finite undirected graph, the number of odd-degree vertices is even. In a directed graph, the total excess of outdegree over indegree is zero. The classes \(\PPA\) and \(\PPAD\) capture search problems whose solutions are guaranteed by these two counting principles~\cite{Papadimitriou94}. They include natural problems from fair division and equilibrium computation, such as consensus halving and Nash equilibrium~\cite{FilosRatsikasGoldberg18,daskalakis2009complexity}.

Low-complexity descriptions of parity arguments have appeared in several settings. Rubinstein's reduction to $\eol$ with local computation is a central ingredient in hardness reductions for approximate Nash equilibrium~\cite{Rubinstein16}, while constant-depth arithmetic descriptions of modulo arguments arise in work on the Chevalley-Warning theorem~\cite{GoosKSZ20}. In this section we study the corresponding Boolean-circuit restrictions for other standard graph problems.

\subsection{Finding a Lonely Node in a Matching with Constant Locality}

We begin with the simplest undirected parity argument. In a set with an even number of points, each point proposes one partner, and the reciprocal proposals form a matching. Points that do not belong to this matching are called lonely; since all other points come in pairs, the number of lonely points is even. Therefore, the existence of a lonely point implies the existence of at least one more lonely point. This problem is known to be \(\PPA\)-complete \cite{BEAME19983}.

\begin{definition}[\(\lonely\)~\cite{BEAME19983}]
An instance is a circuit \(M:\{0,1\}^n\to\{0,1\}^n\) and a known lonely point \(u\), meaning
\[
M(u)=u
\quad\text{or}\quad
M(M(u))\ne u.
\]
A solution is another point \(v\ne u\) satisfying 
\[
M(v)=v
\quad\text{or}\quad
M(M(v))\ne v.
\]
\end{definition}

To analyze the complexity of $\NCzero$-$\lonely$ we  look at one input bit and the output bits that depend on it. It is not hard to see that due to constant locality, some input bit affects only a constant number of outputs. We show that on those coordinates we can define a smaller matching, whose lonely points correspond to lonely points of the original matching.

We first show in  \Cref{lem:local-involution} that in an involution with constant locality a known fixed point guarantees the existence of another fixed point nearby. To prove this lemma, we introduce local identity testing (\Cref{lem:nonfixed}), a technique which we use in all our polynomial-time algorithms. Finally, \Cref{thm:local-lonely} directly uses \Cref{lem:local-involution} to show a polynomial-time algorithm for $\lonely$ with constant locality.

\begin{lemma}
\label{lem:local-involution}
Let \(F:\{0,1\}^n\to\{0,1\}^n\) be an involution (i.e., $F(F(x)) = x, \forall x$) of locality at most \(k\), and let \(u\) be a fixed point (i.e., $F(u) = u$). There is another fixed point \(v\ne u\) with
$
\lVert u\xor v\rVert_0\le k+1.
$
Such a point can be found in time \(2^{k+1}\poly(|F|)\).
\end{lemma}

\noindent Before presenting the proof of \Cref{lem:local-involution}, we prove the following simple lemma about identity testing of functions with small locality. This lemma is used throughout the paper for the design of efficient algorithms.

\begin{lemma}[Local identity testing]
\label{lem:nonfixed}
Let \(C:\{0,1\}^n\to\{0,1\}^n\) have locality at most \(k\). In time
$
O\bigl(n2^{k+1}|C|\bigr)$,
one can either find \(x\) with \(C(x)\ne x\), or certify that \(C=\id\), where $\mathrm{id}(x)=x$ for every $x\in\{0,1\}^n$. Given a point \(z\) such that $C(z) \neq z$, the same bound suffices to find an \(x\ne z\) such that $C(x) \neq x$, or certify that every point other than \(z\) is fixed.
\end{lemma}

\begin{proof}
Let $C_i(x)$ denote the $i$th output bit of $C(x)$. For each output \(i\), the discrepancy predicate \(C_i(x)\ne x_i\) depends only on the input coordinates in 
$
I_i=\operatorname{dep}_C(i)\cup\{i\}
$. This set
 has size at most \(k+1\). To find a non-fixed point, we compute the predicate $C_i(x) \neq x_i$ for all $i \in [n]$ and for all  $2^{|I_i|}$ different assignments. If one of these assignments satisfies \(C_i(x)\ne x_i\), we extend its remaining input bits arbitrarily. The resulting string is not a fixed point for $C$ since by definition $C_i(x) \neq x_i$ for some $x$ and $i$. 
 If no such assignment exists for any coordinate, then $C_i(x)=x_i$ for all $x$  and $i$, which implies that  \(C(x)=x\) for every \(x\).

If we are given a point \(z\), we use an extension different from \(z\) whenever there is an assignment that does not agree with $z$. 

 For each output coordinate \(i\), there are at most \(2^{k+1}\)
assignments in \(I_i\). For each such assignment, we extend it arbitrarily
to a full input and evaluate \(C_i\), which takes \(O(|C|)\) time.
Therefore the total running time is
$
O\bigl(n2^{k+1}|C|\bigr).
$
\end{proof}

\begin{proof}[Proof of \Cref{lem:local-involution}]
We replace \(F\) by the conjugate map
$
\widetilde F(x) =F(x\xor u)\xor u$.

This new map is an involution, preserves locality, and has  \(0^n\) as a fixed point. We relabel \(\widetilde F\) as \(F\) and henceforth without loss of generality we assume that \(F(0^n)=0^n\).
For an input coordinate \(j\), let
\[
A_j=\{i\in[n]:j\in\operatorname{dep}_F(i)\}
\]
be the set of output coordinates affected by \(x_j\), and set \(O_j=A_j\cup\{j\}\). Double counting the input-output dependencies gives
\[
\sum_{j=1}^n |A_j|
=
\sum_{i=1}^n |\operatorname{dep}_F(i)|
\le kn.
\]
Hence there exists a \(j\) with \(|A_j|\le k\). Let us  write \(O=O_j\) and note that \(|O|\le k+1\).
For \(z\in\{0,1\}^{O}\), let \(\bar z\in\{0,1\}^n\) be its extension by zeros outside \(O\). We then define \(G:\{0,1\}^{O}\to\{0,1\}^{O}\) as follows:
\begin{equation}
\label{eq:small-involution}
G(z)=
\begin{cases}
F_O(\bar z),
& \text{ if } F_{[n]\setminus O}(\bar z)=0
  \text{ and }F_O(\bar z)\ne z,\\
z\xor e_j,
& \text{ if }F_{[n]\setminus O}(\bar z)\ne0,\\
z,&\text{otherwise},
\end{cases}
\end{equation}
where \(e_j\) is the unit vector on the coordinates of \(O\).

 We observe that there is a matching of all nonfixed points of \(G\), i.e., two points $x, y$ are matched if $G(x) =y$ and $G(y) = x$.  If the first case applies, then \(F(\bar z)\) is zero outside $O$, i.e., it remains in the subcube supported on $O$. Since \(F\circ F=\id\), the two points $z$ and $F_O(\bar z)$ are paired. If the second case applies, since no output outside \(O\) depends on input \(j\), it holds that
\[
F_{[n]\setminus O}(\bar z)
=
F_{[n]\setminus O}(\bar z\xor e_j).
\]
The second case therefore pairs \(z\) with \(z\xor e_j\). Every remaining point (i.e., a point where the third case applies) is fixed. 
Thus \(G\) is an involution on \(\{0,1\}^{O}\). Since \(F(0^n)=0^n\), this implies that $G(0^O)=0^O$.

 An involution on an even-size set has an even number of fixed points, so \(G\) has a nonzero fixed point \(z\). Such a point cannot fall under either of the first two cases of \eqref{eq:small-involution} because both cases explicitly give \(G(z)=F_O(\bar z)\ne z\) and \(G(z)=z\xor e_j\ne z\).  This point then falls under the last case of \eqref{eq:small-involution}.
Therefore
\[
F_{[n]\setminus O}(\bar z)=0
\qquad\text{and}\qquad
F_O(\bar z)=z,
\]
so \(F(\bar z)=\bar z\). Enumerating the at most \(2^{k+1}\) strings on \(O\) finds this point.
\end{proof}

We now show a polynomial-time algorithm for a $\lonely$ instance with constant locality.

\begin{theorem}[Local LONELY]
\label{thm:local-lonely}
Let \((M,u)\) be a \(\lonely\) instance in which \(M\) has locality at most \(k\). One can find another lonely point \(v\ne u\) in time
$2^{O(k^2)}\poly(|M|)$.
Thus \(\NCzero_k\)-\(\lonely\) is in \(\FP\) for every fixed \(k\).
\end{theorem}

\begin{proof}
We replace \(M\) by the conjugate map
$
\widetilde M(x)=M(x\xor u)\xor u
$ so that the known lonely point is \(0^n\). Without loss of generality, we find a lonely point in $\widetilde M$, which we rename $M$.

If \(n\le k^2+1\), we enumerate the whole cube and return any other lonely point; one exists by the usual parity argument. We may therefore assume that \(n>k^2+1\).

Let \(H=M\circ M\), which has locality at most \(k^2\). We apply \Cref{lem:nonfixed}. If the algorithm finds a nonzero \(x\) with \(H(x)\ne x\), then \(x\) is a lonely point. 

If no nonzero violation is found, we show that $H(0) = 0$. Suppose that \(H(0)\ne0\), we choose an output coordinate $i$ on which \(H_i(0)\neq 0\). The  predicate $H_i(x) \neq x_i$ depends on at most \(k^2+1<n\) input bits and flipping any input bit outside this set preserves the discrepancy. Hence this produces a nonzero point $y$ such that $H_i(y) \neq y_i$, a contradiction. Hence \(H(0)=0\), which implies that \(H=\id\). 

Thus \(M\) is an involution. Since \(0\) is lonely, it must now be a fixed point of \(M\). Applying \Cref{lem:local-involution} we obtain another fixed point. 
\end{proof}

\subsection{Finding the End of Line in Graphs with Constant Locality}

We now turn to the directed analogue of the parity principle. Successor and predecessor circuits propose outgoing and incoming edges, and a proposed edge is part of the graph only when the two circuits agree. The usual definition accepts any disagreement as a solution, whereas the exact version that we define later accepts only nodes that are either sources or sinks.

\begin{definition}[\(\eol\)~\cite{Papadimitriou94}] \label{def:permissiveEOL}
An instance consists of circuits \(S,P:\{0,1\}^n\to\{0,1\}^n\) satisfying $P(0^n)=0^n\ne S(0^n)$. A solution is a vertex \(x \in \{0, 1\}^n\) satisfying
\[
P(S(x))\ne x
\quad\text{or}\quad
\bigl(x\ne0^n\text{ and }S(P(x))\ne x\bigr).
\]
\end{definition}

\noindent We first show that this formulation of $\eol$ is easy when the input circuits $S, P$ are $\NCzero$.

\begin{theorem}[$\NCzero$-$\eol$ $\in$ $\FP$ \cite{rubinstein}]
\label{thm:local-eol-easy}
Let $(S,P)$ be an instance of $\eol$, where the successor circuit \(S\) has locality at most $a$ and the predecessor circuit \(P\) has locality at most $b$ and set $k = ab$. Then this $\eol$ instance can be solved in time
$
O\bigl(n2^{k+1}(|S|+|P|)\bigr).
$
\end{theorem}

\begin{proof}
The composition \(F=P\circ S\) has locality at most \(k\) and it cannot be the identity since $S(P(0^n)) \neq 0^n$. Now we can apply \Cref{lem:nonfixed} to obtain \(x\) with \(P(S(x))\ne x\).
\end{proof}

This formulation of $\eol$ though does not match the intuition of the endpoints of directed paths. In particular, the idea behind constructing a directed graph with nodes $\{0, 1\}^n$ using the circuits $S$ and $P$ is that we place a directed edge $(u, v) \in \{0, 1\}^n \times \{0, 1\}^n$ in the graph if and only if $S(u) = v$ and $P(v) = u$. But if we accept as a solution any node $x$ with $P(S(x)) \neq x$ then these nodes do not necessarily correspond to endpoints of paths; it might very well be that $S(P(x)) \neq x$ as well in which case $x$ is an isolated node, not the end of a path. Thus, the formulation of $\eol$ in \Cref{def:permissiveEOL} allows as solutions either ends of paths or isolated nodes. This leads us to the following exact definition of $\eol$ that only allows end of paths as solutions.

\begin{definition}[\(\eolxor\)]
\label{def:exact-eol}
An instance consists of circuits \(S,P:\{0,1\}^n\to\{0,1\}^n\) satisfying
\begin{equation}
\label{eq:exact-source}
P(0^n)=0^n,
\qquad
S(0^n)\ne0^n,
\qquad
P(S(0^n))=0^n.
\end{equation}
A solution is a vertex $x \neq 0^n$ for which exactly one of the following holds
\begin{equation}
\label{eq:exact-condition}
P(S(x))=x
\qquad\text{,}\qquad
S(P(x))=x.
\end{equation}
\end{definition}

\noindent It is not hard to see that $\eol$ and $\eolxor$ are polynomial time equivalent, and hence they are both $\PPAD$-complete. We leave this as a simple exercise to the reader but a version of this proof has also appeared in \cite{GoosHJMPRT24}.

\begin{lemma}
\label{lem:exact-eol-total}
The problem $\eolxor$ is $\PPAD$-complete.
\end{lemma}

\noindent Despite the fact that $\eol$ and $\eolxor$ are equivalent with polynomial time reductions, the two problems have very different behavior when restricted to $\NCzero$ circuits. We already showed that $\NCzero$-$\eol$ is easy and as we will see below $\NCzero$-$\eolxor$ is $\PPAD$-hard. The distinction in the behavior of the two problems is very natural: $\eol$ only asks for one coordinate that fails to match the input whereas $\eolxor$ additionally asks for a set of equalities to be satisfied, in particular $P(S(x)) = x$ or $S(P(x)) = x$. This requirement of satisfying this set of constraints is what makes $\eolxor$ $\PPAD$-hard even when the input circuits are restricted to belong to  $\NCzero$.

To prove that $\NCzero$-$\eolxor$ is $\PPAD$-hard we start from a local version of \linebreak $\eol$ that has been proved to be $\PPAD$-hard in \cite{Rubinstein16}.

\begin{definition}[$\localeol$~\cite{Rubinstein16}] \label{def:localEOL}
An instance consists of circuits \(S,P:\{0,1\}^n\to\{0,1\}^n\), $V : \{0, 1\}^n \to \{0, 1\}$ such that $S, P$ are in $\NCzero$ and $V(x) = \bigwedge_{a \in [q]} \gamma_a(x)$ with $\gamma_a$ in $\NCzero$ \footnote{ The intuition behind $V$ is that it invalidates some points in $\{0, 1\}^n$.}. We assume that $P(0^n) = 0^n \neq S(0^n)$ and $V(0^n) = 1$. A solution is a vertex \(x \in \{0, 1\}^n\) with $V(x) = 1$ satisfying
\[
P(S(x))\ne x
\quad\text{or}\quad V(S(x)) \neq 1 \quad\text{or}\quad V(P(x)) \neq 1 \quad\text{or}\quad
\bigl(x\ne0^n\text{ and }S(P(x))\ne x\bigr).
\]
\end{definition}

\begin{lemma}[\cite{Rubinstein16}]
\label{lem:local-eol}
The problem $\localeol$ is $\PPAD$-complete.
\end{lemma}

\noindent Starting from this $\PPAD$-complete problem, we can prove that $\NCzero$-$\eolxor$ is $\PPAD$-complete.

\begin{theorem}
\label{thm:local-exact-eol}
For some  constant \(K\), the problem \(\NCzero_K\)-\(\eolxor\) is \(\PPAD\)-complete.
\end{theorem}

\begin{proof}[Proof of \Cref{thm:local-exact-eol}]
  Membership in $\PPAD$ follows from \Cref{lem:exact-eol-total}. For hardness, let $(S, P, V)$ be an instance of $\localeol$ as in \Cref{def:localEOL}, where $V = \bigwedge_{a \in [q]} \gamma_a$ and $S$, $P$, and all $\gamma_a$ have locality at most a constant $c$. Let $m = 2n + q$. We work in the enhanced space $\{0, 1\}^m = \{0, 1\}^n \times \{0, 1\}^n \times \{0, 1\}^q$ and define the following map for $u, w \in \{0, 1\}^n$ and $r \in \{0, 1\}^q$
  \[ T(u,w,r)=\bigl(u,0^n,\rho(u,r)\bigr), \qquad \text{ where }  \rho_a(u,r)=(\neg\gamma_a(u)) \wedge (\neg r_a) \text{ and } \rho = (\rho_1, \dots, \rho_q).\]
   The important property of this map $T$ is the following.

  \begin{lemma}\label{lem:T}
    It holds that $T(u,w,r)=(u,w,r)$ if and only if $w = 0^n$, $r = 0^q$ and $V(u) = 1$.
  \end{lemma}
  \begin{proof}
    By the definition of $T$, we have $T(u, w, r) = (u, w, r)$ if and only if $w = 0^n$ and $r_a = (\neg\gamma_a(u)) \wedge (\neg r_a)$ for all $a \in [q]$. The only solution of this last equation is $r_a = 0$ and $\gamma_a(u) = 1$.
  \end{proof}

  \noindent Next, we need to define how to move forward and backward in this enhanced space. For this we define the following maps $\Phi, \Phi^{-1} : \{0, 1\}^m \to \{0, 1\}^m$
  \[ \Phi(u, w, r) = (w \xor S(u), u \xor P(w \xor S(u)), r), \quad \Phi^{-1}(v, y, r) = (y \xor P(v), v \xor S(y \xor P(v)), r). \]

  \noindent The following properties of $\Phi$ and $\Phi^{-1}$ are simple calculations.

  \begin{lemma}\label{lem:Phi}
    The maps $\Phi$ and $\Phi^{-1}$ are inverses of each other, and they are $\NCzero$ if $S, P$ are $\NCzero$. Moreover, $\Phi(u, 0^n, r) = (S(u), u \xor P(S(u)), r)$ and $\Phi^{-1}(v, 0^n, r) = (P(v), v \xor S(P(v)), r)$.
  \end{lemma}

  \noindent We are now ready to define our $\NCzero$-$\eolxor$ instance. We set
  \[ S^{\star}(u, w, r) = \Phi(u, w, r), \quad\text{and}\quad P^{\star}(v, y, r) = T(\Phi^{-1}(v, y, r)). \]
  First, observe that $S^{\star}$, $P^{\star}$ are $\NCzero$ since all of $T$, $\Phi$, and $\Phi^{-1}$ are $\NCzero$; a direct count shows that their locality is at most $K = c^2 + c + 1$, which does not depend on the size of the instance. They also satisfy the promise \eqref{eq:exact-source}. Indeed, $T(0^m) = 0^m$ by \Cref{lem:T} because $V(0^n) = 1$, and $T(u, w, r)$ does not depend on $w$. Hence \Cref{lem:Phi} and $P(0^n) = 0^n \neq S(0^n)$ give
  \[ P^{\star}(0^m) = T(0^n, S(0^n), 0^q) = 0^m, \qquad S^{\star}(0^m) = (S(0^n), P(S(0^n)), 0^q) \neq 0^m, \]
  and $P^{\star}(S^{\star}(0^m)) = T(0^m) = 0^m$.

  Next, we show that any solution of the $(S^{\star}, P^{\star})$ instance yields a solution to the original $\localeol$ instance. Let $\mathcal{F} = \{(u, 0^n, 0^q) : V(u) = 1\}$ be the set of fixed points of $T$ given by \Cref{lem:T}. Since $P^{\star} \circ S^{\star} = T$ and $S^{\star} \circ P^{\star} = \Phi \circ T \circ \Phi^{-1}$, every state $X \in \{0, 1\}^m$ satisfies
  \[ P^{\star}(S^{\star}(X)) = X \ \Longleftrightarrow\ X \in \mathcal{F}, \qquad S^{\star}(P^{\star}(X)) = X \ \Longleftrightarrow\ \Phi^{-1}(X) \in \mathcal{F}. \]
  A solution $X \neq 0^m$ satisfies exactly one of these two conditions, and we explore each case separately.
  \begin{enumerate}
    \item[$\triangleright$] \textbf{1st case:} $X \in \mathcal{F}$ and $\Phi^{-1}(X) \notin \mathcal{F}$. Then $X = (u, 0^n, 0^q)$ with $V(u) = 1$, and $u \neq 0^n$ because $X \neq 0^m$. By \Cref{lem:Phi}, $\Phi^{-1}(X) = (P(u), u \xor S(P(u)), 0^q)$, which lies outside $\mathcal{F}$ exactly when $S(P(u)) \neq u$ or $V(P(u)) \neq 1$. In either case $u$ is a solution to $\localeol$.

    \item[$\triangleright$] \textbf{2nd case:} $\Phi^{-1}(X) \in \mathcal{F}$ and $X \notin \mathcal{F}$. Then $\Phi^{-1}(X) = (v, 0^n, 0^q)$ with $V(v) = 1$, and by \Cref{lem:Phi}, $X = \Phi(v, 0^n, 0^q) = (S(v), v \xor P(S(v)), 0^q)$. This state lies outside $\mathcal{F}$ exactly when $P(S(v)) \neq v$ or $V(S(v)) \neq 1$. Since $V(v) = 1$, in either case $v$ is a solution to $\localeol$.
  \end{enumerate}
  In both cases the solution is the first block of $X$ or of $\Phi^{-1}(X)$, and is therefore computed in polynomial time.
\end{proof}

\subsection{Finding a Leaf Node in a Graph with Constant Locality}
\label{sec:local-leaf}

We use the ideas developed in the previous case of the $\eolxor$ problem to a $\PPA$-complete problem called $\leaf$ which is a direct generalization of $\eolxor$. This reduction is slightly more complicated than the one for $\eolxor$ and it requires a proof for the local version of the problem with validity constraints that was done by \cite{Rubinstein16} for $\eol$.

A $\leaf$ instance implicitly defines an undirected graph consisting of paths, isolated vertices, and cycles. Given one path endpoint, the goal is to find a different path endpoint.

\begin{definition}[\(\leaf\)~\cite{BEAME19983}]
\label{def:leaf}
An instance consists of two candidate-neighbor circuits
\[
N_0,N_1:\{0,1\}^n\to\{0,1\}^n.
\]
For a vertex \(x\), define its set of reciprocal neighbors by
\[
\Gamma(x)=\left\{y\in\{0,1\}^n\setminus\{x\}: y\in\{N_0(x),N_1(x)\}\text{ and }x\in\{N_0(y),N_1(y)\}\right\}.
\]
The instance also specifies a known leaf \(u\), satisfying
$|\Gamma(u)|=1$. A solution is another vertex \(v\ne u\) satisfying $|\Gamma(v)|=1$.
\end{definition}

Our first step is to define the $\localleaf$ that corresponds to the problem of $\localeol$, introduced by Rubinstein~\cite{Rubinstein16}.

\begin{definition}[\(\localleaf\)]
\label{def:leaf-simple-local}
An instance consists of the circuits
\[
N_0,N_1:\{0,1\}^n\to\{0,1\}^n,
\qquad
V(x)=\bigwedge_{a=1}^q\gamma_a(x),
\]
where $N_0$, $N_1$, and $\gamma_a$ for all $a \in [q]$ are $\NCzero$ circuits. These circuits implicitly define a graph that has vertex set
\(\{x:V(x)=1\}\) and neighbor sets
\[
\Gamma_V(x)=\{y\ne x:V(y)=1,\quad
 y\in\{N_0(x),N_1(x)\},\quad x\in\{N_0(y),N_1(y)\}\}.
\]
The input also gives a valid vertex \(u_0\) with \(|\Gamma_V(u_0)|=1\).
A solution is a valid vertex \(v\ne u_0\) with \(|\Gamma_V(v)|=1\).
\end{definition}

\noindent The next theorem establishes the $\PPA$-completeness of $\localleaf$ with an additional property that will avoid
self-loop issues later in the proof of completeness of $\NCzero$-$\leaf$.

\begin{theorem}
\label{thm:leaf-simple-local-hard}
The problem \(\localleaf\) is \(\PPA\)-complete, even for instances satisfying
\begin{equation}\label{eq:leaf-noself}
V(x)=1\quad\Longrightarrow\quad N_0(x)\ne x\text{ and }N_1(x)\ne x.
\end{equation}
\end{theorem}

\begin{proof}
For membership in $\PPA$, we reduce \(\localleaf\) to unrestricted $\leaf$ by replacing every proposal made by an invalid vertex with a self-proposal. For each $b\in\{0,1\}$ we define 
\[
\widehat N_b(x)=
\begin{cases}
N_b(x), & \text{ if } V(x)=1,\\
x, & \text{ if }V(x)=0.
\end{cases}
\]
Every invalid vertex proposes only itself and hence has no reciprocal edge to any distinct vertex. On valid vertices, the proposals are unchanged, so the reciprocal graph of $(\widehat N_0,\widehat N_1)$ consists of the original graph together with isolated invalid vertices. The circuits $\widehat N_0$ and $\widehat N_1$ have total size $O(|V|+|N_0|+|N_1|)$. This proves membership in $\PPA$.

For hardness, let $(A_0,A_1,u)$ be an unrestricted $\leaf$ instance, where
\[
A_0,A_1:\{0,1\}^{\ell}\to\{0,1\}^{\ell}
\]
are the candidate-neighbor circuits and $u$ is the known leaf. We adapt the local computation trace technique described in the introduction to the undirected setting. At a high level, each original vertex $z$ is represented by a canonical state containing a complete computation trace associated with $z$. Each original edge $\{z,y\}$ is then replaced by an undirected path: starting from either endpoint, we construct the computation trace of the opposite endpoint one elementary step at a time, and the two completed traces are joined by a local swap. The auxiliary vertices on these paths have degree two, while the canonical states preserve the degrees of the original vertices. Hence the leaves of the new graph correspond exactly to the leaves of the original graph.

We now implement this construction. First, we build a circuit \(D\) with fan-in at most two and size polynomial in the size of the original instance. On input $z$, it computes the proposed neighbors $A_b(z)$, together with an activity bit $a_b(z)$ and a return-slot bit $c_b(z)$ for each $b\in\{0,1\}$. Explicitly, $D(z)=(A_0(z),a_0(z),c_0(z),A_1(z),a_1(z),c_1(z))$.

The activity bit $a_b(z)$ indicates whether the $b$-th proposal of $z$ corresponds to a distinct reciprocal neighbor, and hence to an edge incident to $z$. We exclude self-proposals and nonreciprocal proposals, and if both slots propose the same neighbor, we keep only slot zero. More precisely, define
\[
e_b(z)
=
[A_b(z)\ne z]\wedge
\bigl(
[A_0(A_b(z))=z]\vee[A_1(A_b(z))=z]
\bigr),
\]
and set
\[
a_0(z)=e_0(z),
\qquad
a_1(z)=e_1(z)\wedge[A_1(z)\ne A_0(z)].
\]
Thus, each distinct neighbor of $z$ is represented by exactly one active slot.

For an active slot $b$, the return-slot bit $c_b(z)$ specifies the retained proposal at $A_b(z)$ that points back to $z$. Explicitly, we set
\[
c_b(z)=
\begin{cases}
0, & \text{if } A_0(A_b(z))=z,\\
1, & \text{otherwise}.
\end{cases}
\]
On inactive slots, set $c_b(z)=0$.

Active slots therefore occur in reciprocal pairs: if $a_b(z)=1$, $y=A_b(z)$, and $c=c_b(z)$, then
\begin{equation}
\label{eq:source-slot-data}
y\ne z,
\qquad
a_c(y)=1,
\qquad
A_c(y)=z,
\qquad
c_c(y)=b.
\end{equation}
The last equality holds because $b$ is itself the smallest index proposing $y$ at $z$. All these quantities are computed by the unrestricted circuit $D$; we do not require them to be local functions of $z$.

Let $L$ be the number of inputs and gates of $D$, ordered topologically with the $\ell$ input coordinates first. For an input $z$, write
\[
\tau(z)\in\{0,1\}^L
\]
for the complete computation trace of $D(z)$. A string is a complete computation trace of $D$ if and only if every gate coordinate satisfies its gate equation. Each equation involves at most three coordinates, and the first $\ell$ coordinates specify the input and uniquely determine the remaining coordinates. In particular, the values
$A_b(z)$, $a_b(z)$, and $c_b(z)$ occur at designated coordinates
of $\tau(z)$. 

We now define the state space of the new \(\localleaf\) instance, on which the neighbor circuits \(N_0,N_1\) will operate. A state has the form
\[
(h,b,R,W,q)
\in
\{0,1\}\times\{0,1\}\times
\{0,1\}^L\times\{0,1\}^L\times\{0,1\}^L.
\]
The block $R$ is intended to store the complete trace $\tau(z)$ of an original vertex $z$, while $W$ stores a partial computation trace on input $A_b(z)$. For a complete trace $R=\tau(z)$, we write $A_b(R)_j$ for the designated coordinate containing the $j$-th bit of $A_b(z)$, and $a_b(R)$ and $c_b(R)$ for the coordinates containing the corresponding activity and return-slot bits. Each such quantity depends on at most three coordinates of $(b,R)$: the slot bit $b$ and the two candidate designated output coordinates. Thus these values can be read directly from $R$ without reevaluating $D$.

The block $q$ is a unary progress counter recording how many coordinates of $W$ have been computed. The tag $h$ indicates the type of the state: $h=0$ will correspond to canonical vertices and $h=1$ to auxiliary vertices, as defined below.

We define two types of valid vertices. The first are the canonical vertices, which represent the original vertices of the $\leaf$ instance. For each $z\in\{0,1\}^{\ell}$, define
\[
\mathsf C(z)
=
(0,0,\tau(z),0^L,0^L).
\]

The second are auxiliary vertices, which represent intermediate stages in the computation of the trace of a neighboring vertex. For $0\le t\le L$, let $\tau_{\le t}(y)$ denote the first $t$ coordinates of $\tau(y)$ followed by $L-t$ zeros. For each slot $b\in\{0,1\}$ of $z$ and each $0\le t\le L$, define
\[
\mathsf H(z,b,t)
=
\bigl(
1,b,\tau(z),\tau_{\le t}(A_b(z)),1^t0^{L-t}
\bigr).
\]
For each active slot \(b\), the sequence
\[
\mathsf H(z,b,0),\ldots,\mathsf H(z,b,L)
\]
retains the complete trace $\tau(z)$ while the trace of the neighbor $A_b(z)$ is constructed one coordinate at a time.

Equivalently, the valid states are precisely the canonical vertices
$\mathsf C(z)$ and the auxiliary vertices $\mathsf H(z,b,t)$ associated
with active slots.

We next show that validity is a conjunction of constant-locality predicates. For each trace coordinate $j$, let $\phi_j(R,W,b)$ be the value that should be written at coordinate $j$ when computing the trace of the neighbor selected by $b$. If $j$ is an input coordinate, this is the corresponding stored bit $A_b(R)_j$. If $j$ is a gate coordinate, it is the value of that gate on its input coordinates in $W$. Each $\phi_j$ therefore depends on at most three input bits.

The validity tests first require $R$ to satisfy every gate equation of $D$, and require
\[
q_{j+1}\le q_j
\qquad\text{for every }j<L.
\]
When $h=0$, they additionally require $b=0$, $W=0^L$, and $q=0^L$, each by coordinatewise tests. When $h=1$, they require $a_b(R)=1$ and, for every $j\in[L]$,
\[
q_j=0 \ \Longrightarrow\ W_j=0,
\qquad
q_j=1 \ \Longrightarrow\ W_j=\phi_j(R,W,b).
\]
Each condition reads only constantly many bits, including the tag when needed. Since the coordinates are topologically ordered, every input to a computed gate lies in the computed prefix. Consequently, when $q=1^t0^{L-t}$, these conditions force $W=\tau_{\le t}(A_b(z))$, where $z$ is the input encoded in $R$. Their conjunction therefore defines a validity predicate $V$ accepting exactly the states specified above.

We now define the two neighbor circuits on valid states. The first neighbor circuit moves backward along an auxiliary path:
\[
N_0(x)=
\begin{cases}
\mathsf H(z,0,0),
    & x=\mathsf C(z),\\[1mm]
\mathsf C(z),
    & x=\mathsf H(z,b,0),\\[1mm]
\mathsf H(z,b,t-1),
    & x=\mathsf H(z,b,t),\ 1\le t\le L.
\end{cases}
\]
The second neighbor circuit moves forward along the path and performs
the terminal swap:
\[
N_1(x)=
\begin{cases}
\mathsf H(z,1,0),
    & x=\mathsf C(z),\\[1mm]
\mathsf H(z,b,t+1),
    & x=\mathsf H(z,b,t),\ 0\le t<L,\\[1mm]
\mathsf H(A_b(z),c_b(z),L),
    & x=\mathsf H(z,b,L).
\end{cases}
\]
At a canonical vertex, these formulas also specify proposals through inactive slots: if $a_b(z)=0$, the state $\mathsf H(z,b,0)$ is invalid and therefore does not belong to the vertex set.

To verify constant locality, we describe the elementary steps on the partial computation trace explicitly. Set $q_0=1$ and $q_{L+1}=0$. For a forward step with $t<L$, update the counter and the partial trace by
\[
q_j^{+}=q_{j-1},
\qquad
W_j^{+}
=
\begin{cases}
\phi_j(R,W,b), & q_{j-1}=1\text{ and }q_j=0,\\
W_j, & \text{otherwise}.
\end{cases}
\]
On a valid state, the condition in the first case holds exactly at $j=t+1$, so this evaluates the next elementary step of the computation. For a backward step with $t>0$, use
\[
q_j^{-}=q_{j+1},
\qquad
W_j^{-}
=
\begin{cases}
0, & q_j=1\text{ and }q_{j+1}=0,\\
W_j, & \text{otherwise}.
\end{cases}
\]
This removes the last computed coordinate. Both updates preserve $R$ and $b$, and every output coordinate depends on only constantly many input bits.

The boundary transitions also have constant locality. On valid counters, $q_1=0$ detects $t=0$, and $q_L=1$ detects $t=L$. Entry from a canonical state sets the tag to one and the slot to the index of the neighbor circuit, preserves $R$, and sets $W$ and $q$ to zero. The return from $\mathsf H(z,b,0)$ resets the tag and slot to zero. At $t=L$, the forward proposal is implemented by
\begin{equation}
\label{eq:leaf-terminal-swap}
(1,b,R,W,1^L)
\longmapsto
(1,c_b(R),W,R,1^L).
\end{equation}
Here $R=\tau(z)$ and $W=\tau(A_b(z))$. The return-slot bit $c_b(R)$ stored in $R$ identifies the active slot at $A_b(z)$ that points back to $z$. The update exchanges the two trace blocks and sets the slot to this return index, without evaluating any vector equality.

The cases above are selected using only the tag and the first or last counter bit. Hence every output coordinate of $N_0$ and $N_1$ has an absolute constant bound on its number of input dependencies. These coordinate formulas define the circuits on all bit strings, including malformed states, without evaluating $V$. No particular behavior on invalid states is required, since the graph contains only the vertices accepted by $V$.

It remains to verify the structure of the resulting graph. Consider an original edge represented by active slots $(z,b)$ and $(y,c)$, where $y=A_b(z)$ and $c=c_b(z)$. The elementary forward and backward steps give reciprocal edges between successive states on each side. At the terminal states, \eqref{eq:source-slot-data} ensures that the swap in \eqref{eq:leaf-terminal-swap} is reciprocal as well. Thus the original edge is replaced by the undirected path
\begin{align*}
\mathsf C(z)
\leftrightarrow
\mathsf H(z,b,0)
\leftrightarrow\cdots\leftrightarrow
\mathsf H(z,b,L)
\longleftrightarrow
\mathsf H(y,c,L)
\leftrightarrow\cdots\leftrightarrow
\mathsf H(y,c,0)
\leftrightarrow
\mathsf C(y).
\end{align*}
Each original edge is therefore replaced by an undirected path, with the middle long edge proposed by $N_1$ at both endpoints.

Every auxiliary valid state identifies its original vertex through $R$, its incident slot through $b$, and its position along the computation through $q$. The interiors of paths corresponding to distinct original edges are therefore disjoint. Every auxiliary valid state has two distinct reciprocal neighbors. A canonical state $\mathsf C(z)$ has exactly one reciprocal neighbor for each active slot of $z$, so its degree equals the degree of $z$ in the original graph.

Moreover, neither neighbor circuit fixes a valid state. A transition between a canonical state and an auxiliary state changes the tag; an elementary computation step changes the counter; and a terminal swap exchanges the traces of two distinct original vertices. A proposal from a canonical state along an inactive slot also changes the tag, even though its target is invalid. This proves \eqref{eq:leaf-noself}.

Finally, the state length, the number of local validity predicates, and the sizes of the neighbor circuits are polynomial in the original instance size. The neighbor circuits and the individual validity predicates have locality bounded by an absolute constant. The known leaf \(u\) maps to \(\mathsf C(u)\), which can be constructed in time polynomial in the size of the original \(\leaf\) instance by evaluating \(D\) on \(u\). Every other valid leaf must be a canonical state $\mathsf C(z)$ with $z\ne u$, and the degree preservation above implies that $z$ is a leaf of the original instance. Reading the first $\ell$ coordinates of $R$ recovers $z$. This completes the reduction and proves hardness.
    
\end{proof}

The next step, as in the case of $\eolxor$ is to remove the validity circuit $V$ that is not $\NCzero$. This is the main goal in the proof of main theorem of this section.

\begin{theorem}[Local \(\leaf\)]
\label{thm:leaf-no-return-main}
For some universal constant \(K\), reciprocal-proposal
\(\NCzero_K\)-\(\leaf\) is \(\PPA\)-complete.
\end{theorem}

\begin{proof}
Membership is immediate. For hardness, take an instance
\((N_0,N_1,V,u)\) from the $\localleaf$ problem as defined in \Cref{thm:leaf-simple-local-hard}, we are going to assume the promise of the theorem that
\begin{equation}
\label{eq:leaf-no-self}
V(x)=1\quad\Longrightarrow\quad N_0(x)\ne x\text{ and }N_1(x)\ne x.
\end{equation}

We start by expressing the condition that $\{x,y\}$ is an edge as a symmetric conjunction of local predicates. For $\{x,y\}$ to be an edge we first need to have that $V(x) = V(y) = 1$. This can be expressed using the following $q$ predicates
\[
\delta_a(x,y)=\gamma_a(x)\wedge\gamma_a(y)
\qquad a\in[q].
\]

The next useful observation is that checking whether $y=N_0(x)$ or $y=N_1(x)$ can also be expressed as an AND of $\NCzero$ predicates using the distributive law for $\wedge$ and $\vee$. Define
\[
e_{b,i}(x,y)=[N_{b,i}(x)=y_i],
\]
then observe that
\begin{equation}
\label{eq:two-choice-distribution}
[y=N_0(x)\text{ or }y=N_1(x)]
\quad\Longleftrightarrow\quad
\bigwedge_{(i,j)\in[n]^2}
 \bigl(e_{0,i}(x,y)\vee e_{1,j}(x,y)\bigr).
\end{equation}
Indeed, if neither equality holds, choose a coordinate \(i\) where the
first fails and a coordinate \(j\) where the second fails. The associated
clause is false. The converse follows because either vector equality
makes every clause true. There are only \(n^2\) clauses, and every clause
has constant locality. We can hence define
\begin{equation}
\label{eq:leaf-symmetric-tests}
\delta_{ij}(x,y)=
 \bigl(e_{0,i}(x,y)\vee e_{1,j}(x,y)\bigr)
 \wedge
 \bigl(e_{0,i}(y,x)\vee e_{1,j}(y,x)\bigr).
\end{equation}
Relabel the collection of $\delta_a$ and $\delta_{i j}$ as \(\delta_1,\ldots,\delta_t\), where
\(t=q+n^2\). Every predicate is invariant under exchanging \(x,y\)
and belongs to $\NCzero$. We hence have that
\begin{equation}
\label{eq:leaf-edge-check}
\bigwedge_{a=1}^t\delta_a(x,y)=1
\quad\Longleftrightarrow\quad
\{x,y\}\text{ is an edge of the input graph of $\localleaf$}.
\end{equation}
Observe that here the implication $(\Rightarrow)$ requires that \(x\ne y\) which is implied by \eqref{eq:leaf-no-self}.\\

Let $r=(r_1,\ldots,r_t) \in \{0, 1\}^{2 t}$, where every $r_a \in \{0, 1\}^2$ for all $a \in [t]$.
For a Boolean value $\tau$, we define \(\chi_\tau\) by
\[
\begin{array}{c|cccc}
s&00&01&10&11\\\hline
\chi_1(s)&00&00&00&00\\
\chi_0(s)&01&10&00&00
\end{array}.
\]
We are now ready to define the corresponding function $T$ that we used in the proof of \Cref{thm:local-exact-eol}.
\[
T(x,y,r)=(x,y,\rho(x,y,r)), \qquad \text{where} \quad
\rho_a(x,y,r)=\chi_{\delta_a(x,y)}(r_a),
\]
The reason for using these predicates $\chi_\tau$ instead of negation is that $\chi_0$ has a three-cycle which is important for this proof. Unlike a bit flip, it has no point that returns to itself after either one or two applications.

\begin{lemma}
\label{lem:leaf-no-return-T}
The map \(T\) has constant locality. For \(X=(x,y,r)\), the following are
equivalent:
\[
T(X)=X \quad \Longleftrightarrow \quad T^2(X)=X \quad \Longleftrightarrow \quad
 \{x,y\}\text{ is an edge and }r=0^{2t}.
\]
\end{lemma}

\begin{proof}
If \(\delta_a(x,y)=1\), then \(\chi_1\) maps every block to \(00\), so
one or two applications return the original block exactly when it was
\(00\). If \(\delta_a(x,y)=0\), the blocks \(00,01,10\) form a three-cycle
and \(11\) enters that cycle. Neither one nor two applications return any
block to itself. Applying these facts to each block and using \eqref{eq:leaf-edge-check} proves the equivalence. Each output bit of \(T\) reads at most one
local predicate and one two-bit block.
\end{proof}

\noindent For convenience we also define
\[
\Psi(x,y,r)=(y,x,\rho(x,y,r))
\]
which satisfies the following property due to \Cref{lem:leaf-no-return-T}
\begin{equation}
\Psi^2(x,y,r)=(x,y,r)
\quad\Longleftrightarrow\quad
\{x,y\}\text{ is an edge and }r=0^{2t}.
\label{lem:leaf-no-return-Psi}
\end{equation}

\noindent To see why \Cref{lem:leaf-no-return-Psi} is true
let \(\sigma(x,y,r)=(y,x,r)\). The symmetry of each \(\delta_a\) implies
\(\sigma \circ T=T \circ \sigma\). Hence, $\Psi^2=(\sigma T)(\sigma T)=T^2$ and \Cref{lem:leaf-no-return-Psi} follows from \Cref{lem:leaf-no-return-T}. \\

We are now ready to define our final neighbor circuits of the $\NCzero$-$\leaf$ that we are using for the reduction. The domain space is $\{0, 1\} \times \{0, 1\}^n \times \{0, 1\}^n \times \{0, 1\}^t \times \{0, 1\}^t$. 

We are going to distinguish the vertices of the form $(0, x, w, r)$ with $x, w \in \{0, 1\}^n$ and $r \in \{0, 1\}^{2t}$ from the vertices of the form $(1, x, y, r)$ with $x, y \in \{0, 1\}^n$ and $r \in \{0, 1\}^{2t}$. We define the circuits $N_0^{\star}$ and $N_1^{\star}$ as follows
\begin{align}
N_b^\star(0,x,w,r)
 &= (1, x, N_b(x),r), \qquad b\in\{0,1\},
 \label{eq:leaf-no-return-centers}\\
N_0^\star(1,x,y,r)
 &=(0,x,0^n,\rho(x,y,r)),
 \label{eq:leaf-no-return-port0}\\
N_1^\star(1,x,y,r)
 &= (1, y, x, \rho(x,y,r)) =(1,\Psi(x,y,r)) .
 \label{eq:leaf-no-return-port1}
\end{align}
The goal of the block $w$ is to pad a center to the same length as an auxiliary vertex. Only centers with $w=0^n$ will have valid neighbors.

We check all possible reciprocal edges. A vertex that starts with the bit $0$ can only be adjacent to
a vertex that starts with $1$, and vertex that starts with $1$ has only one proposal to vertex that starts with $0$. Let \(y=N_b(x)\). The proposal in \eqref{eq:leaf-no-return-centers} is reciprocal exactly when
\[
w=0^n \qquad\text{and}\qquad \rho(x,y,r)=r.
\]
By ~\Cref{lem:leaf-no-return-T}, the latter equality holds if and only if \(r=0^{2t}\) and \(\{x,y\}\) is an edge of the original graph. Thus all such edges are precisely of the form
\[
\{(0,x,0^n,0^{2t}), (1,x,y,0^{2t})\}
\qquad\text{for }y\in\Gamma_V(x).
\]

\noindent There are also edges between vertices that start with a bit $1$. These edges are reciprocal exactly when
\(\Psi^2(x,y,r)=(x,y,r)\) and \(\Psi(x,y,r)\ne (x,y,r)\). By
\Cref{lem:leaf-no-return-Psi}, these are precisely the edges
\[
\{(1,x,y,0^{2t}),
(1,y,x,0^{2t})\}
\qquad\text{for all }\{x,y\}\text{ edges in the input graph}.
\]
Therefore every original edge $\{x,y\}$ is replaced by the undirected path
\[
(0,x,0,0) \longleftrightarrow (1,x,y,0) \longleftrightarrow (1,y,x,0) \longleftrightarrow (0,y,0,0).
\]
Each of the intermediate vertices that begin with a bit $1$ has degree two. Every other vertex that begins with $1$ is isolated, because both kinds of reciprocal edge require the
same condition from ~\Cref{lem:leaf-no-return-T} and~\Cref{lem:leaf-no-return-Psi}.

Every vertex that begins with $0$ and has $w \neq 0^n$ or $r \neq 0^{2t}$ is isolated again due to \Cref{lem:leaf-no-return-T}. Therefore we conclude that
\[
\deg((0,x,0^n,0^{2 t}))=|\Gamma_V(x)|.
\]
Thus the leaves of the new instance described by $N_0^{\star}$, $N_1^{\star}$ correspond exactly to the leaves in the original $\localleaf$ instance. The known initial leaf is $(0,u,0^n,0^{2t})$, and any other
leaf decodes to a non-trivial leaf of the original $\localleaf$ instance.

Finally, it is easy to see that both $N_0^{\star}$ and $N_1^{\star}$ are $\NCzero$ circuits.
\end{proof}

\section{Local Search}
\label{sec:local-search}

Local search problems ask us to improve a current solution by moving to a better nearby solution. The class \(\PLS\) captures this idea when the search space may be exponentially large but is described implicitly. A $\PLS$-instance specifies how to evaluate a solution and how to move to a neighboring solution. A solution is a state for which no improving move is available. Such a state must exist because the potential strictly improves along every valid move and the search space is finite~\cite{JohnsonPY88}. This framework includes many discrete optimization problems and also serves as a starting point for reductions to continuous optimization~\cite{DumraufMonien13,DaskalakisP11,FGHS23}.

In our setting, we ask what happens when these local-search rules are themselves given by very simple circuits. We study this phenomenon through three standard problems, \(\iter,\localopt\) and \(\eopl\).

\subsection{Iterating a Map with Constant Locality}

In \(\iter\), the current state also serves as the potential: progress is measured by the numerical value of the state itself. This makes it possible to use output locality directly when searching for a terminal point.

\begin{definition}[\(\iter\)~\cite{Morioka01,FGHS23}]
An instance is a circuit \(C:\{0,1\}^n\to\{0,1\}^n\) and a point \(u\) satisfying \(C(u)>u\). A solution is a point \(x\) such that either
\[
C(x)<x \qquad \text{ or } \qquad
\Big(C(x)>x
\qquad\text{and}\qquad
C(C(x))=C(x)\Big).
\]
\end{definition}

Starting from \(u\) and repeatedly applying \(C\), the value of the current vertex cannot increase forever. Eventually the transition decreases, or it reaches a fixed point. With unrestricted circuits, finding where this happens is \(\PLS\)-complete. We show that when \(C\) has constant locality, we do not need to follow the trajectory. We can construct the largest string \(x\) for which \(C(x)\ne x\) and obtain a solution from that string as shown in \Cref{thm:iter-local}.

\begin{theorem}[Local ITER]
\label{thm:iter-local}
A locality-\(k\) instance \((C,u)\) of \(\iter\) can be solved in time
$
O\bigl(nk2^{k+1}|C|\bigr)$.
In particular, \(\NCzero_k\)-\(\iter\) is in \(\FP\) for every constant \(k\).
\end{theorem}

\begin{proof}
For each output coordinate \(i\), let
$
I_i=\operatorname{dep}_C(i) \cup \{i\}$.
 We first find  all assignments \(\alpha\in\{0,1\}^{I_i}\) for which \(C_i(\alpha)\ne\alpha_i\). For every such assignment, we form the lexicographically largest full string \(x(i,\alpha)\) extending \(\alpha\) by setting every coordinate outside \(I_i\) to one. Let \(x^*\) be the largest of all these candidates. A candidate exists because the promise \(C(u)>u\) implies that \(C\ne\id\).

Every candidate is a nonfixed point. Conversely, if \(x\) is any nonfixed point and for coordinate \(i\) it holds that \(C_i(x)\ne x_i\), then the candidate formed by extending \(x|_{I_i}\) with one in every other coordinate is at least \(x\). Hence \(x^*\) is the largest nonfixed point of \(C\).

If \(C(x^*)<x^*\), return \(x^*\). Otherwise \(C(x^*)> x^*\), since by definition of $x^*$, \(C(x^*) \neq x^*\) . By maximality, \(C(x^*)\) is fixed, and therefore
\[
C(C(x^*))=C(x^*).
\]
Thus \(x^*\) is a solution of the second type. For the running time, for each output coordinate \(i\), there are at most \(2^{k+1}\) assignments in \(I_i\). For each such assignment, we extend it by ones outside \(I_i\), evaluate \(C_i\) on the resulting string in time \(O(|C|)\), and compare the resulting candidate with the current maximum in time \(O(k)\). Summing over all \(n\) output coordinates gives
\(
O\bigl(nk2^{k+1}|C|\bigr).
\)
\end{proof}

\subsection{Iterating a Map with Constant Depth}

The preceding algorithm relies essentially on constant locality and does not extend to unbounded-fan-in constant-depth circuits. In an \(\ACzero\) circuit, an output bit can depend on all input bits, even though the circuit has constant depth. We use this ability to show that \(\iter\) is $\PLS$-complete when restricted to constant depth circuits.

\begin{theorem}[Constant-depth ITER]
\label{thm:iter-ac0}
There is a constant \(d\) such that \(\ACzero_d\)-\(\iter\) is \(\PLS\)-complete.
\end{theorem}

\begin{proof}
Membership is immediate. We now show the hardness.  Let \((C,u)\) be an \(\iter\) instance.  We use the local computation-trace construction from the proof of \Cref{thm:leaf-simple-local-hard}, with the same circuit normalization. Write
\[
\tau_C(v)\in\{0,1\}^{n+g}
\]
for the complete computation trace of \(C\) on input \(v\), where \(g\) is the number of gates of $C$.

We use the local computation trace technique  to define a constant-depth circuit $C'$.
The input of $C'$ has the form
\[
\sigma=(x,w_x,k,w_y)\in\{0,1\}^{n+3g},
\]
where the block \((x,w_x)\) is intended to be the complete computation trace of \(C(x)\), \(w_y\) is intended to be a partial computation trace of \(C(y)\) where $y = C(x)$ and $k$ is a unary progress counter supposed to measure the progress done so far in the computation of $C(y)$. 

We classify each input $\sigma=(x,w_x,k,w_y)$ as either valid or invalid. A valid input is one where (1) \((x,w_x)=\tau_C(x)\), (2) \(y > x\), where $y$ is the output stored in $w_x$ (i.e., $y = C(x)$), (3) the unary progress counter $k$ has the form $k=1^j0^{g-j}$ to
record that the values of the first $j$ gates in $w_y$ have been computed, and (4) the first $j$ entries of $w_y$ agree with the corresponding gate computations of \(C(y)\). 
 Checking whether an input is valid can be done in \(\ACzero\), since it is the conjunction of constant-arity gate checks and constant-depth comparisons.

On a valid state with an incomplete second trace $w_y$, $C'$ evaluates the next gate in the computation of $C(y)$ and increases the one-coordinates of $k$ by one. Once the trace is complete, let $z$ correspond to the output gates of $w_y$.  If \(z>y\), $C'$ outputs  a fresh valid state based at \(y\) (i.e., it outputs $(y, w_y, 0^g, 0^g)$); otherwise it outputs the current state. On invalid states, $C'(\sigma) = \sigma$. Equivalently,

\[
C'(\sigma)=
\left\{
\begin{aligned}
\sigma,
& \text{if }\sigma\text{ is invalid},
& \text{(i)}\\
(x,w_x,1^{j+1}0^{g-j-1},w_y'),
& \text{if }\sigma\text{ is valid and }k=1^j0^{g-j},\ j<g,
& \text{(ii)}\\
(y,w_y,0^g,0^g),
& \text{if }\sigma\text{ is valid, }k=1^g,\text{ and }z>y,
& \text{(iii)}\\
\sigma,
& \text{if }\sigma\text{ is valid, }k=1^g,\text{ and }z\le y,
& \text{(iv)}
\end{aligned}
\right.
\]

where \(w_y'\) is obtained from \(w_y\) by writing the value of gate \(j+1\).

Every output bit is a constant-depth multiplexer controlled by the validity test, the counter $k$, and the comparison $z>y$, so the resulting map \(C'\) has a fixed depth independent of the instance.

We observe that every nontrivial transition increases the state. A step of type (ii) advances the counter $k$, while a step of type (iii) replaces \(x\) by \(y>x\). 

We set $
U=(\tau_C(u),0^g,0^g)
$; observe that since $C(u) > u$, the state $U$ is valid, and case (ii) gives $C'(U)>U$.

 A target solution is the state immediately before a fixed point, since \(C'\) never decreases. The reached fixed point is valid and contains
\[
y=C(x)>x,
\qquad
z=C(y)\le y.
\]
If \(z<y\), then \(y\) is a decreasing point of \(C\). If \(z=y\), then \(x\) satisfies \(C(x)>x\) and \(C(C(x))=C(x)\). In either case we recover a solution of the original instance.
\end{proof}

\subsection{Local Optimization with Constant Locality}

We next separate the transition rule from the potential. The successor circuit proposes one move, while a second circuit assigns a lexicographic potential to every state. This is the standard single-successor formulation of local optimization.

\begin{definition}[\(\localopt\)]
An instance consists of circuits
\[
S:\{0,1\}^N\to\{0,1\}^N,
\qquad
V:\{0,1\}^N\to\{0,1\}^M.
\]
A solution is a point \(x\) satisfying
\[
V(S(x))\le V(x),
\]
where potential strings are compared lexicographically.
\end{definition}

A global maximizer of \(V\) is always a solution, and unrestricted \(\localopt\) is the standard single-successor complete problem for \(\PLS\)~\cite{JohnsonPY88}.

\begin{theorem}[Local LOCALOPT]
\label{thm:local-localopt}
\(\NCzero_4\)-\(\localopt\) is \(\PLS\)-complete. 
\end{theorem}

\begin{proof}
Membership follows from the fact that unrestricted \(\localopt\) is in \(\PLS\). For hardness, we reduce from unrestricted \(\localopt\). Let
\[
S_0:\{0,1\}^n\to\{0,1\}^n,
\qquad
V_0:\{0,1\}^n\to\{0,1\}^m
\]
be an arbitrary instance. Define \(F:\{0,1\}^n\to\{0,1\}^n\) by
\[
F(x)=
\begin{cases}
S_0(x), & \text{if } V_0(S_0(x))>V_0(x),\\
x, & \text{otherwise}.
\end{cases}
\]
Then \(V_0(F(x))\ge V_0(x)\), with strict inequality exactly when \(x\) is not a solution of the original instance.

We use the local computation-trace construction from the proof of \Cref{thm:leaf-simple-local-hard}. As there, the complete computation trace contains the input coordinates followed by the gate values in topological order, and all gates have fan-in at most two. For a circuit \(C\) with \(d\) input coordinates and \(r\) gates, write
\[
\tau_C(v)\in\{0,1\}^{d+r},
\qquad v\in\{0,1\}^d,
\]
for its complete computation trace. Let \(L\) be the length of \(\tau_{V_0}(x)\), construct a circuit \(H\) whose size is polynomial in the size of the original \(\localopt\) instance:
\[
H:\{0,1\}^n\to\{0,1\}^{n+L},
\qquad
H(x)=\bigl(F(x),\tau_{V_0}(F(x))\bigr).
\]
Let \(g\) be the length of \(\tau_H(x)\). Thus
\[
\tau_{V_0}(x)\in\{0,1\}^L,
\qquad
\tau_H(x)\in\{0,1\}^g.
\]

Set \(N=n+L+2g\). A state of the new instance has the form
\[
X=(x,z,w,q)
\in
\{0,1\}^n\times\{0,1\}^L\times\{0,1\}^g\times\{0,1\}^g,
\]
where \(z\) is intended to store the complete trace \(\tau_{V_0}(x)\), \(w\) is a work trace for the computation of \(H(x)\), and \(q\) is a unary progress counter. A well-formed progress counter has the form
\[
q=1^k0^{g-k},
\qquad 0\le k\le g,
\]
and enables the first \(k\) coordinates of the work trace.

For each \(j\in[L]\), let \(\eta_j(x,z)\in\{0,1\}\) be the value prescribed at coordinate \(j\) of the \(V_0\)-trace. For an input coordinate, this is the corresponding bit of \(x\); for a gate coordinate, it is the value of the gate on its predecessor coordinates in \(z\). Define \(\gamma_i(x,w)\in\{0,1\}\), for \(i\in[g]\), in the same way for the \(H\)-trace. Each \(\eta_j\) and \(\gamma_i\) depends on at most two input bits. For each \(r\in[n]\), let \(a_r\in[g]\) be the designated coordinate of \(\tau_H(x)\) containing \(F(x)_r\). For each \(j\in[L]\), let \(b_j\in[g]\) be the designated coordinate of \(\tau_H(x)\) containing \(\tau_{V_0}(F(x))_j\). Let \(c_s\in[L]\), for \(s\in[m]\), be the designated coordinate in \(\tau_{V_0}(x)\) containing \(V_0(x)_s\).

We define the target successor
\[
S^\star:\{0,1\}^N\to\{0,1\}^N,
\qquad
S^\star(X)=(x',z',w',q'),
\]
coordinatewise. Set \(q_0=1\). For each \(i\in[g]\), define
\[
q_i'=
\begin{cases}
q_{i-1}, & \text{if }q_g=0,\\
0, & \text{if }q_g=1,
\end{cases}
\qquad
w_i'=
\begin{cases}
\gamma_i(x,w), & \text{if }q_i=0,\\
w_i, & \text{if }q_i=1.
\end{cases}
\]
For each \(r\in[n]\) and \(j\in[L]\), define
\[
x_r'=
\begin{cases}
x_r, & \text{if }q_g=0,\\
w_{a_r}, & \text{if }q_g=1,
\end{cases}
\qquad
z_j'=
\begin{cases}
z_j, & \text{if }q_g=0,\\
w_{b_j}, & \text{if }q_g=1.
\end{cases}
\]
These formulas define \(S^\star\) on the entire Boolean cube. When \(q=1^k0^{g-k}\) with \(k<g\), the successor preserves \(x,z\) and the first \(k\) coordinates of \(w\), updates every remaining coordinate according to its local equation, and advances the progress counter to \(1^{k+1}0^{g-k-1}\). When \(q=1^g\), it copies the designated work-trace coordinates into \(x,z\) and resets the progress counter to \(0^g\).

For the potential, we define \(V^\star\) using five blocks in decreasing lexicographic priority. The first checks whether \(q=1^k0^{g-k}\) for some \(0\le k\le g\). For such a counter, the second checks the first \(k\) coordinates of \(w\); each unfinished coordinate contributes a one, so correctly completing the next coordinate leaves this block unchanged. The third checks whether \(z=\tau_{V_0}(x)\). The fourth records the value read from \(z\), which equals \(V_0(x)\) when that trace is correct. The final block is \(q\), which increases at each intermediate step. Placing the value block before \(q\) ensures that an improvement in \(V_0\) outweighs the counter reset at the end of the computation.

More precisely, define the check bits
\[
\begin{aligned}
\mathsf{Prog}_i(q)
  &=q_i\vee\neg q_{i+1},
  &&i\in[g-1],\\
\mathsf{Work}_i(x,w,q)
  &=\neg q_i\vee[w_i=\gamma_i(x,w)],
  &&i\in[g],\\
\mathsf{Trace}_j(x,z)
  &=[z_j=\eta_j(x,z)],
  &&j\in[L].
\end{aligned}
\]
Let \(\mathsf{Prog}(q)\), \(\mathsf{Work}(x,w,q)\), and \(\mathsf{Trace}(x,z)\) be the corresponding vectors of check bits, and set
\[
\mathsf{Val}(z)=(z_{c_1},\ldots,z_{c_m}).
\]
With \(M=3g+L+m-1\), define \(V^\star:\{0,1\}^N\to\{0,1\}^M\) by
\[
V^\star(X)
=\mathsf{Prog}(q)\,\Vert\,\mathsf{Work}(x,w,q)\,\Vert\,
\mathsf{Trace}(x,z)\,\Vert\,\mathsf{Val}(z)\,\Vert\,q.
\]
Here \(\Vert\) denotes concatenation, and the leftmost bit is most significant.

We now characterize the solutions of the constructed instance. Suppose first that \(q\) is not well formed. If \(q_g=1\), then \(q'=0^g\), so
\[
\mathsf{Prog}(q')=1^{g-1}>\mathsf{Prog}(q).
\]
If \(q_g=0\), then \(q'=(1,q_1,\ldots,q_{g-1})\), and hence
\[
\mathsf{Prog}_1(q')=1,
\qquad
\mathsf{Prog}_i(q')=\mathsf{Prog}_{i-1}(q)
\quad(2\le i\le g-1).
\]
At the first zero of \(\mathsf{Prog}(q)\), the new vector has a one, and all earlier coordinates remain one. Thus \(\mathsf{Prog}(q')>\mathsf{Prog}(q)\) in this case as well, so a state with a malformed progress counter is not a solution.

Suppose next that \(q=1^k0^{g-k}\) with \(k<g\). For each \(i\le k\), the work-trace coordinate and all of its predecessors are preserved, so its work-consistency check is unchanged. The newly enabled coordinate satisfies
\[
w'_{k+1}
=\gamma_{k+1}(x,w)
=\gamma_{k+1}(x',w'),
\]
because \(x'=x\) and every predecessor trace coordinate has index at most \(k\) and is therefore preserved. Its check equals one both before the transition, when disabled, and after the transition. All later work-consistency checks remain disabled. Consequently,
\[
\mathsf{Work}(x',w',q')=\mathsf{Work}(x,w,q).
\]
The progress-check, trace-consistency, and value blocks are also unchanged, while \(q'>q\). Hence \(V^\star(S^\star(X))>V^\star(X)\), and every solution must satisfy \(q=1^g\).

Suppose now that \(q=1^g\). If \(w\ne\tau_H(x)\), then some work-consistency check fails. The successor resets \(q\) to \(0^g\), making every work-consistency check equal to one. Since the progress-check block remains \(1^{g-1}\), the potential strictly increases.

If \(w=\tau_H(x)\) but \(z\ne\tau_{V_0}(x)\), the transition gives
\[
x'=F(x),
\qquad
z'=\tau_{V_0}(F(x)).
\]
The new trace-consistency vector is \(1^L\), whereas the old one has a zero. The progress-check and work-consistency blocks remain all ones, so the potential again strictly increases.

It remains to consider \(q=1^g\) with both traces correct. The first three potential blocks are unchanged, and the value vectors before and after the transition are
\[
\mathsf{Val}(z)=V_0(x),
\qquad
\mathsf{Val}(z')=V_0(F(x)).
\]
If \(V_0(S_0(x))>V_0(x)\), then \(F(x)=S_0(x)\), and the value block strictly increases. Otherwise \(F(x)=x\); all preceding potential blocks are unchanged, while the final progress block decreases from \(1^g\) to \(0^g\). Thus
\[
\begin{aligned}
V^\star(S^\star(X))\le V^\star(X)
\quad\Longleftrightarrow\quad
& q=1^g,\quad w=\tau_H(x),\\
& z=\tau_{V_0}(x),\quad V_0(S_0(x))\le V_0(x).
\end{aligned}
\]
In particular, the \(x\)-block of every solution is a solution of the original instance.

Finally, each work-trace update and each work-consistency check reads one progress bit, its own trace bit, and at most two bits used in its local equation, for a total of at most four input bits. Each trace-consistency check depends on at most three bits. Each coordinate copied into \(x\) or \(z\) depends on the final progress bit, its old value, and one designated work-trace bit. Progress updates and progress checks depend on at most two bits, and value coordinates and the final progress block depend on one bit. Therefore
\[
\loc(S^\star)\le4,
\qquad
\loc(V^\star)\le4.
\]
The reduction runs in time polynomial in the size of the original \(\localopt\) instance, and a solution is decoded by returning its \(x\)-block. This proves \(\PLS\)-hardness and completes the proof.
\end{proof}

\subsection{Finding the End of Potential Line in Graphs with Constant Locality}

\(\eopl\) combines a directed line with an explicit potential. A valid line edge is expected to increase the potential, and a solution is either an inconsistency in the line or an edge on which the potential fails to increase.

\begin{definition}[\(\eopl\)~\cite{fearnley2018}]
An instance consists of circuits \(S,P:\{0,1\}^n\to\{0,1\}^n\) and \(V:\{0,1\}^n\to\{0,1\}^m\) satisfying
\[
P(0^n)=0^n\ne S(0^n) \qquad \text{ and }
\qquad
V(0^n)=0^m.
\]
A solution is either a permissive \(\eol\) solution (i.e.,  \(x \in \{0, 1\}^n\) s.t.
$P(S(x))\ne x$ or $
\bigl(x\ne0^n$ and $S(P(x))\ne x\bigr)$), or a point \(x\) satisfying
\[
S(x)\ne x,
\qquad
P(S(x))=x,
\qquad
V(S(x))\le V(x).
\]
\end{definition}

The problem \(\eopl\) is complete for \(\CLS=\PPAD\cap\PLS\)~\cite{FGHS23,GoosHJMPRT24}. By definition, every permissive \(\eol\) solution is also an \(\eopl\) solution. Therefore, if the successor and predecessor circuits are local, there is no need to inspect the potential circuit at all: the algorithm from \Cref{thm:local-eol-easy} already returns a valid solution.

\begin{theorem}[Local EOPL]
\label{cor:eopl-local}
Suppose the successor and predecessor maps in an \(\eopl\) instance have constant localities. Then the instance is solvable in polynomial time, with no restriction on the potential circuit.
\end{theorem}

\begin{proof}
We directly apply \Cref{thm:local-eol-easy} to \((S,P)\). The returned point is already a permissive solution of the \(\eopl\) instance.
\end{proof}

\subsection{Finding the End of Potential Line in Graphs with Constant Depth}
At constant depth, we can encode the potentially arbitrary depth circuits in an $\eopl$ instance to constant depth circuits using local computation traces. This shows that $\eopl$ remains $\CLS$-complete when restricted to constant depth circuits.

\begin{theorem}[Constant-depth EOPL]
\label{thm:eopl-ac0}
There is a constant \(d\) such that \(\ACzero_d\)-\(\eopl\) is \(\CLS\)-complete.
\end{theorem}

\begin{proof}
Membership follows from the fact that \(\eopl\in\CLS\). For hardness, let \((S,P,V)\) be an arbitrary \(\eopl\) instance, where \(S,P:\{0,1\}^n\to\{0,1\}^n\) and \(V:\{0,1\}^n\to\{0,1\}^m\) such that \(P(0^n)=0^n\), \(S(0^n)\ne0^n\), and \(V(0^n)=0^m\).  We may assume that every gate has fan-in at most two without loss of generality.

If \(P(S(0^n))\ne0^n\), then \(0^n\) is already a permissive \(\eol\) solution. In this case, we output a fixed instance, e.g.,
\[
S_{\mathrm{fix}}(b)=1,\qquad
P_{\mathrm{fix}}(b)=0,\qquad V_{\mathrm{fix}}(b)=b,
\]
and decode every target solution to \(0^n\). Henceforth, we assume \(P(S(0^n))=0^n\).

An edge of the graph defined by $(S, P)$ is a pair of distinct vertices \(x,y\) for which \(S(x)=y\) and \(P(y)=x\).  Our construction replaces each such edge by a path that constructs the complete computation trace associated with \(y\) while retaining that of \(x\), and then erases the trace associated with \(x\).  We first construct auxiliary circuits \(S',P'\) and a potential \(V'\); at the end, we change the state encoding to put the designated source at the all-zero string.
We define the circuit
\[
H:\{0,1\}^n\to\{0,1\}^{4n+m},
\qquad
H(x)=\bigl(S(x),P(x),P(S(x)),S(P(x)),V(x)\bigr).
\]
The first four output blocks will let us check whether an original vertex has an incoming or outgoing edge; the last output supplies its potential. We use the local computation-trace construction from the proof of \Cref{thm:leaf-simple-local-hard}, with the same circuit normalization. Write
\[
\tau_H(x)\in\{0,1\}^s
\]
for the complete computation trace of \(H\) on input \(x\), where \(s\) counts the input and gate coordinates. The first \(n\) coordinates contain \(x\), and the outputs of \(H\) occur at designated coordinates of the trace.

For \(0\le j\le s\), let
\[
\tau_{H,\le j}(x)\in\{0,1\}^s
\]
denote the first \(j\) coordinates of \(\tau_H(x)\), followed by \(s-j\) zeros.
For any fixed \(j\), given an input string \(a\in\{0,1\}^n\) and a proposed partial trace \(W\in\{0,1\}^s\), we can check whether \(W=\tau_{H,\le j}(a)\) in constant depth.

We define the Boolean functions \(\operatorname{out},\operatorname{in} :\{0,1\}^n\to\{0,1\}\), which specify whether $x$ has an outgoing or an incoming edge:
\[
\begin{aligned}
\operatorname{out}(x)=1
&\iff S(x)\ne x\ \text{ and }\ P(S(x))=x,\\
\operatorname{in}(x)=1
&\iff P(x)\ne x\ \text{ and }\ S(P(x))=x.
\end{aligned}
\]
 Given a complete computation trace \(\tau_H(x)\), we can check these conditions in constant depth.

Set \(N=4s+1\). A state of the new $\eopl$ instance $(S', P', V')$ consists of  a triple \(\sigma=(A,B,t)\in\{0,1\}^{s}\times\{0,1\}^{s}\times\{0,1\}^{2s+1}\), where $A$ and $B$ hold complete or partial computation traces and $t$ is a unary progress counter that records the current step of the construction. A well-formed progress counter has the form
\[
t=1^r0^{2s+1-r},
\qquad 0\le r\le2s+1.
\]

We divide the input states into valid and invalid. There are three types of valid states: 
\begin{enumerate}
    \item $Z_x=(\tau_H(x),0^s,0^{2s+1})$ (i.e., \(A\) holds the complete computation trace of $H(x)$ and \(B\) is empty)
    \item $T_j(x)=\bigl(\tau_H(x),\tau_{H,\le j}(S(x)),1^j0^{2s+1-j}\bigr)$ for $1\le j\le s$ when \(\operatorname{out}(x)=1\) (i.e., \(A\) holds the complete computation trace of $H(x)$ and $B$ holds a partial computation trace for $H(S(x))$)
    \item $E_j(y)=\bigl(\tau_{H,\le j}(P(y)),\tau_H(y),1^{2s+1-j}0^j\bigr)$ for $0\le j\le s$ when \(\operatorname{in}(y)=1\) (i.e., $B$ holds the complete computation trace for $H(y)$ and  $A$ holds a partial computation trace for $H(P(y))$).
\end{enumerate}

For each fixed progress value \(r\), validity is checked by the condition \(t=1^r0^{2s+1-r}\), local trace-consistency tests, zero-padding checks, and constant-depth comparisons. We evaluate these checks for all possible values of \(r\) in parallel and accept if any case passes, giving a constant-depth validity circuit.

For every original edge \(x\to y=S(x)\), we create the following path in the new instance
\begin{equation}
Z_x\to T_1(x)\to\cdots\to T_s(x)
\to E_s(y)\to E_{s-1}(y)\to\cdots\to E_0(y)\to Z_y.
\label{eq:eopl-clocked-path}
\end{equation}
The auxiliary successor \(S'\) defines these arrows, and the auxiliary predecessor \(P'\) defines the backward direction. At a canonical state \(Z_x\), set \(S'(Z_x)=Z_x\) if \(\operatorname{out}(x)=0\), and set \(P'(Z_x)=Z_x\) if \(\operatorname{in}(x)=0\).
On every invalid state \(Z\), we also set \(S'(Z)=P'(Z)=Z\). Each elementary forward or backward step computes or erases one trace coordinate, while the boundary transitions copy or clear trace blocks. The appropriate update is selected by constant-depth checks of validity, the unary progress counter, and the incoming- and outgoing-edge conditions. Thus \(S'\) and \(P'\) are constant-depth circuits whose sizes are polynomial in the size of the original instance.

We now argue that any inconsistency in $S'$ or $P'$ occurs only in valid states of type 1.  Every invalid state is a fixed point, so it suffices to show that every valid state of type 2 or 3 has a predecessor and a successor. Each auxiliary state identifies a unique original edge through the complete trace stored in \(A\) or \(B\), while the unary progress counter specifies its position along that edge's replacement path.  

An inconsistency can thus occur only at a state of type 1. If \(x\) has both an incoming and an outgoing edge, the two paths meet consistently there. If it has neither, \(Z_x\) is fixed by both maps. If it has an incoming edge but no outgoing edge, then \(P(S(x))\ne x\): when \(S(x)\ne x\), this follows from \(\operatorname{out}(x)=0\); when \(S(x)=x\), it follows from \(P(x)\ne x\). Symmetrically, an outgoing edge without an incoming edge implies \(S(P(x))\ne x\). The case \(x=0^n\) is excluded from this missing-predecessor solution condition, as required by the permissive \(\eol\) definition. Thus, the first \(n\) bits of \(A\) at any inconsistency form a solution for the original instance.

We call the transition from \(T_s(x)\) to \(E_s(S(x))\) a switch. Define the potential
\[
V':\{0,1\}^{4s+1}\to\{0,1\}^{m+2s+1}.
\]
Its first \(m\) bits store the original potential, and its last \(2s+1\) bits record progress between successive switches in unary. We define
\[
V'(\sigma)=
\begin{cases}
0^{m+2s+1},
& \text{if }\sigma=Z_{0^n},\\
V(x)\,\Vert\,1^{s+1}0^s,
& \text{if }\sigma=Z_x,\ x\ne0^n,\\
V(x)\,\Vert\,1^{s+1+j}0^{s-j},
& \text{if }\sigma\text{ is valid and }\sigma=T_j(x),\\
V(y)\,\Vert\,1^{s-j}0^{s+1+j},
& \text{if }\sigma\text{ is valid and }\sigma=E_j(y),\\
0^{m+2s+1},
& \text{if }\sigma\text{ is invalid}.
\end{cases}
\]

To evaluate \(V'\), we read the designated potential coordinates from the complete trace stored in \(A\) or \(B\). The last \(2s+1\) bits are constants selected by the unary progress counter \(t\). One additional equality test handles \(Z_{0^n}\). Thus \(V'\) is a constant-depth circuit whose size is polynomial in the size of the original instance.

The potential's progress block is \(0^{2s+1}\) at \(E_s(y)\), gains one leading one at each erasure step, and gains another one on the transition from \(E_0(y)\) to \(Z_y\). It continues to advance as the next trace is computed. Consequently, every edge in \eqref{eq:eopl-clocked-path} other than a switch preserves the original-potential block and strictly increases the unary progress block, apart from the designated source edge. For that edge, the input promises and \(P(S(0^n))=0^n\) give \(\operatorname{out}(0^n)=1\) and \(\operatorname{in}(0^n)=0\). There is therefore no nontrivial edge entering \(Z_{0^n}\), and its outgoing edge goes to \(T_1(0^n)\), where the potential is \(0^m\,\Vert\,1^{s+2}0^{s-1}>0\). The special value at the source thus preserves strict increase.

At a switch from \(T_s(x)\) to \(E_s(S(x))\), the original-potential block changes from \(V(x)\) to \(V(S(x))\), while the unary progress block changes from \(1^{2s+1}\) to \(0^{2s+1}\). Lexicographic comparison therefore gives
\[
V'(E_s(S(x)))\le V'(T_s(x))
\quad\Longleftrightarrow\quad
V(S(x))\le V(x).
\] 
The corresponding original edge also satisfies \(S(x)\ne x\) and \(P(S(x))=x\). Hence every nontrivial target edge with nonincreasing potential yields a potential-violation solution in the original instance by reading \(x\) from \(A\). Invalid states, and representative states $Z_x$  with $\operatorname{out}(x)=0$, do not give such solutions, since their successor equals the state itself.

Let \(c\in\{0,1\}^N\) be the encoding of \(Z_{0^n}\). We can compute \(c\) in time polynomial in the size of the original instance by evaluating \(H\) on \(0^n\) and recording its complete computation trace. For two bit strings of the same length, \(\oplus\) denotes coordinatewise XOR. We define the final target circuits by
\[
\bar S(z)=S'(z\oplus c)\oplus c,\qquad
\bar P(z)=P'(z\oplus c)\oplus c,\qquad
\bar V(z)=V'(z\oplus c).
\]
This relabels every auxiliary state \(u\) as \(u\oplus c\), so \(Z_{0^n}\) becomes \(0^N\). The source properties proved above give
\[
\bar P(0^N)=0^N\ne \bar S(0^N),\qquad
\bar P(\bar S(0^N))=0^N,\qquad \bar V(0^N)=0^{m+2s+1}.
\]
Thus \((\bar S,\bar P,\bar V)\) satisfies the EOPL input promises.

Given a solution \(z\) in \((\bar S,\bar P,\bar V)\), we first recover its auxiliary state \(z\oplus c=(A,B,t)\). An inconsistency solution must be a state of type 1. A potential-violation solution must be the state \(T_s(x)\) immediately before a switch. In either case, the first \(n\) bits of \(A\) give a solution of the original instance. 
\end{proof}

\section{Pigeonhole Principle}
\label{sec:pigeon}

The pigeonhole principle is another fundamental source of total search. The classes \(\PPP\), \(\PWPP\), and $\PEPP$ study functions on exponentially large domains that are presented by circuits, and ask for collisions, distinguished preimages, or points outside the image~\cite{Papadimitriou94,Jerabek16}. These classes have close connections to cryptographic primitives and to the complexity of pseudorandomness~\cite{SotirakiZZ18,KomargodskiNY,Korten22}.

Low-depth restrictions are particularly natural here. Cryptographic computations can often be represented using \(\NCzero\) randomized encodings~\cite{ApplebaumIK06}, and recent work on the related problem of range avoidance has studied constant-depth and constant-locality circuits directly~\cite{RSW22,GLW22,GGNS23}. We consider four related search tasks: \(\pigeon\), \(\collision\), the empty-image problem \(\emptyph\), and the reconstruction problem \(\lossy\). We define these problems in the corresponding sections. 

\subsection{Constant Locality PIGEON is Hard}
\label{sec::PPP}

We begin with the canonical complete problem for \(\PPP\). For a length-preserving function, either two inputs collide or the function is a permutation and therefore has a preimage of the distinguished output \(0^n\). 

\begin{definition}[\(\pigeon\)]
An instance is a circuit \(C:\{0,1\}^n\to\{0,1\}^n\). A solution is either a pair of distinct points \(x,y\) with \(C(x)=C(y)\), or a point \(x\) with \(C(x)=0^n\).
\end{definition}

We show that $\pigeon$ remains $\PPP$-complete even for circuits with constant locality. First, we construct a local computation to convert the input circuit into a constant-depth circuit while preserving collisions and preimages of the distinguished zero output (\Cref{lem:pigeon-ac0}). Second, we apply a perfect randomized encoding to reduce the locality of the circuit while preserving the same two types of solutions (\Cref{lem:pigeon-nc0}). 

\begin{lemma}
\label{lem:pigeon-ac0}
There is a constant \(d\) such that
\[
\pigeon\le \ACzero_d\text{-}\pigeon.
\]
\end{lemma}

\begin{proof}

Let \(C:\{0,1\}^n\to\{0,1\}^n\) be a \(\pigeon\) instance. We may assume that \(C\) has fan-in two and that its \(g\) gates are topologically ordered; let \(\tau_C(x)\in\{0,1\}^{n+g}\) denote the complete computation trace of \(C\) on input \(x\), that is, \(x\) followed by the values of all gates. A state of the new instance is a pair \((x,w)\in\{0,1\}^n\times\{0,1\}^g\), where \(w\) stores proposed gate values, and it is valid exactly when \((x,w)=\tau_C(x)\). Let \(y\in\{0,1\}^n\) consist of the designated output coordinates of \((x,w)\). For each gate \(i\in[g]\), let \(\phi_i(x,w)\) be the value prescribed by its local gate equation, and define
\[
e_i=w_i\xor\phi_i(x,w),
\qquad
e=(e_1,\ldots,e_g),
\qquad
E=\bigvee_{i=1}^g e_i,
\]
so that \(E=0\) exactly when \((x,w)\) is valid. We define \(C':\{0,1\}^{n+g}\to\{0,1\}^{n+g}\) by
\begin{equation}
\label{eq:trace-map}
C'(x,w)=
\begin{cases}
(y,0^g),&\text{if } E=0,\\
(x,e),&\text{if }E=1.
\end{cases}
\end{equation}
Every \(e_i\) is a constant-size check, and the disjunction and the final multiplexer have constant depth, so \(C'\) has constant depth.

If \(C'(x,w)=0^{n+g}\), then \(E=0\), and hence \(C(x)=y=0^n\). Now let two distinct states collide under \(C'\). They cannot be one valid and one invalid state, because the last \(g\) output bits are zero in the first case and nonzero in the second. They cannot both be invalid either: equal outputs give the same \(x\) and the same error vector \(e\), and since \(\phi_i\) reads only \(x\) and \(w_1,\ldots,w_{i-1}\), the equations \(w_i=\phi_i(x,w)\xor e_i\) determine \(w\) uniquely in topological order. Hence both states are valid, say \(\tau_C(x^{(1)})\) and \(\tau_C(x^{(2)})\). Then \(x^{(1)}\ne x^{(2)}\), and equality of the outputs gives \(C(x^{(1)})=C(x^{(2)})\).
\end{proof}

The above construction gives us constant depth but not constant  locality. To reduce the locality to four, we use perfect randomized encodings~\cite{ApplebaumIK06}. The theorem below lists exactly the properties needed in our reductions.

\begin{theorem}[Perfect local randomized encodings \cite{ApplebaumIK06, RSW22}]
\label{thm:perfect-encoding}
Given a polynomial-size circuit
$
C:\{0,1\}^n\to\{0,1\}^{\ell}
$
of depth at most a constant \(d\), one can construct in polynomial time a locality-four circuit
$
\widehat C:\{0,1\}^{n+m}\to\{0,1\}^{\ell+m}
$,
a polynomial-time decoder \(\operatorname{Dec}\), and a polynomial-time simulator
$
\operatorname{Sim}:\{0,1\}^{\ell}\times\{0,1\}^{q}
\to\{0,1\}^{\ell+m}
$, where \(q\) is the polynomially bounded randomness length of the simulator,
with the following properties:
\begin{romanenumerate}
\item \(\operatorname{Sim}(C(x);U_q)\) and \(\widehat C(x,U_m)\) are identically distributed;
\item \(\operatorname{Sim}(U_{\ell};U_q)\) is uniform on \(\{0,1\}^{\ell+m}\);
\item for every \(x,w\),
\begin{equation}
\label{eq:exact-fiber}
\operatorname{Dec}(w)=C(x)
\quad\Longleftrightarrow\quad
\exists r\in\{0,1\}^m:\widehat C(x,r)=w;
\end{equation}
\item for every fixed \(x\), the map \(r\mapsto\widehat C(x,r)\) is injective,
\end{romanenumerate}
where  \(U_t\) denotes the uniform distribution on \(\{0,1\}^t\).
In particular, the input-output length difference of $C$ is preserved in $\widehat C$.
\end{theorem}

Property (i) is the perfect privacy property: the distribution of the encoding \(\widehat C(x,U_m)\) depends only on the value \(C(x)\), and can be reproduced exactly from \(C(x)\) by the simulator. Property (ii) is the balance property: if the simulated value is uniform, then the resulting encoded output is also uniform. We use properties (i), (ii), and (iv) below to show that the supports corresponding to different values of \(C(x)\) are disjoint, which allows us to preserve the distinguished zero output in the reduction for \(\pigeon\). Property (iii) says that every encoded output has a well-defined original value, and hence lets us decode an encoded output. Property (iv) says that, once the original input is fixed, two different random tapes cannot produce the same encoded output. So, it ensures that a collision cannot be caused only by two different random tapes for the same input. We use these facts to decode collisions.

In the proof of \Cref{lem:pigeon-nc0}, we need one additional consequence of perfect simulation formalized in the following lemma.  The lemma says that an encoded output belongs to the support of only one simulated function value. We use this fact to  align the distinguished zero output of the new \(\pigeon\) instance with the distinguished zero output of the old one.

\begin{lemma}
\label{lem:support-separation}
If
$
\widehat C(x,r)\in\Supp(\operatorname{Sim}(z))$,
then \(z=C(x)\), where \(\operatorname{Sim}(z)\) denotes the distribution \(\operatorname{Sim}(z;U_q)\).
\end{lemma}

\begin{proof}
For an output string \(w\), let \(p_z(w)=\Pr[\operatorname{Sim}(z)=w]\). By property (ii), 
\[2^{-\ell}\sum_{z\in\{0,1\}^{\ell}}p_z(w)=2^{-(\ell+m)},
\]
that is, \(\sum_{z\in\{0,1\}^{\ell}}p_z(w)=2^{-m}\). Now let \(w=\widehat C(x,r)\). By properties (i) and (iv),
\[
p_{C(x)}(w)=\Pr[\widehat C(x,U_m)=w]=2^{-m},
\]
since exactly one random tape maps \(x\) to \(w\). As every \(p_z(w)\) is nonnegative, it follows that \(p_z(w)=0\) for every \(z\ne C(x)\).
\end{proof}

Using the ingredients described above, we can now show that $\pigeon$ with constant locality remains $\PPP$-complete. 

\begin{lemma}
\label{lem:pigeon-nc0}
For every constant \(d\),
$
\ACzero_d\text{-}\pigeon
\le
\NCzero_4\text{-}\pigeon
$.
\end{lemma}

\begin{proof}
Let \(C:\{0,1\}^n\to\{0,1\}^n\) have depth at most \(d\), let \(\widehat C:\{0,1\}^{n+m}\to\{0,1\}^{n+m}\) be its encoding from \Cref{thm:perfect-encoding}, and define \(C'(x,r)=\widehat C(x,r)\xor\alpha\), where \(\alpha=\operatorname{Sim}(0^n;0^q)\). Since XOR with a fixed string preserves locality, \(C'\) is a valid \(\NCzero_4\)-\(\pigeon\) instance.

Suppose that two distinct inputs \((x,r)\ne(x',r')\) satisfy \(C'(x,r)=C'(x',r')\), and let \(w=\widehat C(x,r)=\widehat C(x',r')\). Applying \eqref{eq:exact-fiber} to both inputs gives \(C(x)=\operatorname{Dec}(w)=C(x')\). If \(x=x'\), property (iv) would imply that \(r=r'\); hence \(x\ne x'\), and \((x,x')\) is a collision for \(C\). If instead \(C'(x,r)=0^{n+m}\), then \(\widehat C(x,r)=\alpha\in\Supp(\operatorname{Sim}(0^n))\), and \Cref{lem:support-separation} gives \(C(x)=0^n\).
\end{proof}

Combining \Cref{lem:pigeon-ac0,lem:pigeon-nc0} proves locality-four \(\PPP\)-completeness of \(\pigeon\).

\subsection{Constant Depth COLLISION Reduces to Constant Locality}

The weak pigeonhole principle removes the distinguished output and instead considers a function whose output is shorter than its input. A collision is then guaranteed solely by the difference between the domain and codomain sizes.

\begin{definition}[\(\collision\)]
An instance is a circuit \(C:\{0,1\}^n\to\{0,1\}^{\ell}\) with \(\ell<n\). A solution is a pair of distinct points \(x,y\) with \(C(x)=C(y)\).
\end{definition}

The class \(\PWPP\) consists of the search problems reducible to \(\collision\)~\cite{Jerabek16}. Here the randomized encoding is simpler to use: we only need to decode two equal encoded outputs, with no distinguished zero output to preserve.

\begin{lemma}
\label{lem:collision-nc0}
For every constant \(d\),
$
\ACzero_d\text{-}\collision
\le
\NCzero_4\text{-}\collision$.

\end{lemma}

\begin{proof}
Let \(C:\{0,1\}^n\to\{0,1\}^{\ell}\) have depth at most \(d\), where \(\ell<n\). Its randomized encoding has the form
\[
\widehat C:\{0,1\}^{n+m}\to\{0,1\}^{\ell+m}.
\]
The length difference is preserved, so this is a valid \(\collision\) instance. If two encoded inputs collide, decoding gives \(C(x)=C(x')\). Injectivity in the random tape rules out \(x=x'\), so $(x, x')$ forms a collision for $C$.
\end{proof}

Conversely, every locality-four circuit has an equivalent polynomial-size constant depth representation, since each output bit depends on at most four input bits.  Thus constant depth \(\collision\) and locality-four \(\collision\) have the same complexity up to polynomial-time reductions. We do not know whether either restriction remains \(\PWPP\)-complete.

\subsection{Constant Locality EMPTY is Hard}

We also consider the range-avoidance counterpart of \(\pigeon\). After removing one specified input from the domain, the remaining inputs cannot cover the whole codomain, and the task is to find a missed output.

\begin{definition}[\(\emptyph\)]
An instance is a circuit \(C:\{0,1\}^n\to\{0,1\}^n\) and an excluded input \(u\in\{0,1\}^n\). A solution is a point $y \in \{0,1\}^n$ such that 
\[
\nexists x \in \{0,1\}^n \setminus \{u\} :  C(x) = y.
\]
\end{definition}

The standard definition fixes \(u=0^n\). Allowing \(u\) in the instance is equivalent by precomposing with \(x\mapsto x\xor u\), which preserves depth and locality. The class \(\PEPP\) consists of the search problems reducible to \(\emptyph\)~\cite{KKMP21}.

We show that $\emptyph$ with constant locality circuits is $\PEPP$-hard by using the same two-step approach as in \Cref{sec::PPP}.

\begin{lemma}
\label{lem:empty-ac0}
There is a constant \(d\) such that
$\emptyph\le \ACzero_d\text{-}\emptyph$.
\end{lemma}

\begin{proof}
Let \((C,u)\) be an instance of \(\emptyph\), let \(C':\{0,1\}^{n+g}\to\{0,1\}^{n+g}\) be the constant-depth circuit of \eqref{eq:trace-map}, and set \(U=\tau_C(u)\), which is computed by evaluating \(C\) on \(u\).

Let \(Y=(y,a)\) be a solution of \((C',U)\). We claim that \(a=0^g\). Otherwise, the recurrence \(w_i=\phi_i(y,w_1,\ldots,w_{i-1})\xor a_i\) defines a string \(w\) whose error vector is \(a\ne0^g\). The state \((y,w)\) is therefore invalid, so \((y,w)\ne U\) and \(C'(y,w)=(y,a)=Y\), contradicting the choice of \(Y\). Thus \(Y=(y,0^g)\). If \(C(x)=y\) for some \(x\ne u\), then \(\tau_C(x)\ne U\) and \(C'(\tau_C(x))=(y,0^g)=Y\), again a contradiction. Hence \(y\) is a solution of \((C,u)\).
\end{proof}

\begin{lemma}
\label{lem:empty-nc0}
For every constant \(d\), $\ACzero_d\text{-}\emptyph \le \NCzero_4\text{-}\emptyph.
$
\end{lemma}

\begin{proof}
Let \((C,u)\) be a depth-\(d\) instance of \(\emptyph\), let \(\widehat C:\{0,1\}^{n+m}\to\{0,1\}^{n+m}\) be the encoding of \(C\) from \Cref{thm:perfect-encoding}, and exclude \(U'=(u,0^m)\); then \((\widehat C,U')\) is a valid \(\NCzero_4\)-\(\emptyph\) instance. Let \(Y\) be a solution of this instance, and set \(y=\operatorname{Dec}(Y)\). If \(C(x)=y\) for some \(x\ne u\), property \eqref{eq:exact-fiber} gives an \(r\) with \(\widehat C(x,r)=Y\). Since \((x,r)\ne U'\), this contradicts the choice of \(Y\). Hence \(y\) solves the original instance.
\end{proof}

It follows that \(\emptyph\) remains \(\PEPP\)-complete at locality four.

\subsection{Finding a Failed Reconstruction}
\label{sec:lossy}

The reconstruction problem \(\lossy\) uses the same compression setting as \(\collision\), but asks for a different kind of solution. Instead of finding two inputs that form a collision in a compressing function, it asks for one input that is not recovered correctly when it is used to evaluate a compressing and then an expanding function.

\begin{definition}[\(f(n)\)-\(\lossy\)]
Let \(f(n)<n\). An instance consists of circuits
\[
C:\{0,1\}^n\to\{0,1\}^{f(n)},
\qquad
D:\{0,1\}^{f(n)}\to\{0,1\}^n.
\]
A solution is an \(x\) with \(D(C(x))\ne x\).
\end{definition}

The problem is total because \(D\circ C\) has image size at most \(2^{f(n)}<2^n\). Its deterministic complexity is connected to explicit incompressible objects and certified derandomization~\cite{Korten22,LiPT24,FlemingEtAl26}.

\begin{theorem}
\label{thm:lossy-local}
Let \(C\) and \(D\) be circuits with  localities at most \(a\) and \(b\), respectively. Then \(f(n)\)-\(\lossy\) can be solved in time
$O\bigl(n2^{k+1}(|C|+|D|)\bigr)$, where  \(k=ab\).
For fixed \(a,b\), this gives a deterministic polynomial-time algorithm.
\end{theorem}

\begin{proof}
The composition \(F=D\circ C\) has locality at most \(k\) and size $|F|=O(|C|+|D|)$. It cannot be the identity because its image has size at most \(2^{f(n)}\). Applying \Cref{lem:nonfixed} we find \(x\) with \(F(x)\ne x\).
\end{proof}

\section*{AI disclosure}
We used OpenAI's GPT-5.6 Pro to assist with restructuring and language editing. Some parts of the proofs of Theorems~\ref{thm:leaf-simple-local-hard}, \ref{thm:leaf-no-return-main}, \ref{thm:local-localopt}, and \ref{thm:eopl-ac0} were proved with the assistance of GPT-5.6 Pro and Claude Fable 5. The rest of the proofs were produced by the authors. The authors take full responsibility for the correctness and originality of all the statements, proofs, and references.

\bibliographystyle{alpha}
\bibliography{bib}

@misc{rubinstein,
  author       = {Joshua Brakensiek and Aviad Rubinstein},
  howpublished = {Private Communication},
}

@inproceedings{bernasconi2026complexity,
  title={The complexity of min-max optimization with product constraints},
  author={Bernasconi, Martino and Castiglioni, Matteo},
  booktitle={Proceedings of the 58th Annual ACM Symposium on Theory of Computing},
  pages={489--499},
  year={2026}
}

@inproceedings{FlemingEtAl26,
  author    = {Noah Fleming and Stefan Grosser and Siddhartha Jain
               and Jiawei Li and Hanlin Ren and Morgan Shirley
               and Weiqiang Yuan},
  title     = {Total Search Problems in {ZPP}},
  booktitle = {17th Innovations in Theoretical Computer Science Conference
               (ITCS 2026)},
  series    = {LIPIcs},
  volume    = {362},
  pages     = {60:1--60:26},
  year      = {2026},
  doi       = {10.4230/LIPIcs.ITCS.2026.60}
}

@inproceedings{KKMP21,
  author    = {Robert Kleinberg and Oliver Korten and Daniel Mitropolsky
               and Christos H. Papadimitriou},
  title     = {Total Functions in the Polynomial Hierarchy},
  booktitle = {12th Innovations in Theoretical Computer Science Conference
               (ITCS 2021)},
  series    = {LIPIcs},
  volume    = {185},
  pages     = {44:1--44:18},
  year      = {2021},
  doi       = {10.4230/LIPIcs.ITCS.2021.44}
}

@inproceedings{pippenger1979simultaneous,
  title={On simultaneous resource bounds},
  author={Pippenger, Nicholas},
  booktitle={20th Annual Symposium on Foundations of Computer Science (sfcs 1979)},
  pages={307--311},
  year={1979},
  organization={IEEE}
}

@inproceedings{hastad1986almost,
  title={Almost optimal lower bounds for small depth circuits},
  author={H{\aa}stad, Johan},
  booktitle={Proceedings of the eighteenth annual ACM symposium on Theory of computing},
  pages={6--20},
  doi={10.1145/12130.12132},
  year={1986}
}

@article{furst1984parity,
  title={Parity, circuits, and the polynomial-time hierarchy},
  author={Furst, Merrick and Saxe, James B and Sipser, Michael},
  journal={Mathematical systems theory},
  volume={17},
  number={1},
  pages={13--27},
  year={1984},
  publisher={Springer}
}

@inproceedings{jin2023complexity,
  title={The Complexity of Infinite-Horizon General-Sum Stochastic Games},
  author={Jin, Yujia and Muthukumar, Vidya and Sidford, Aaron},
  booktitle={14th Innovations in Theoretical Computer Science Conference (ITCS 2023)},
  pages={76:1--76:20},
  doi={10.4230/LIPIcs.ITCS.2023.76},
  year={2023},
  organization={Schloss Dagstuhl--Leibniz-Zentrum f{\"u}r Informatik}
}

@inproceedings{daskalakis2023complexity,
  title={The complexity of {M}arkov equilibrium in stochastic games},
  author={Daskalakis, Constantinos and Golowich, Noah and Zhang, Kaiqing},
  booktitle={The Thirty Sixth Annual Conference on Learning Theory},
  pages={4180--4234},
  year={2023},
  organization={PMLR}
}

@article{hollender2024computational,
  title={The computational complexity of finding stationary points in non-convex optimization},
  author={Hollender, Alexandros and Zampetakis, Manolis},
  journal={Mathematical Programming},
  volume={213},
  pages={281--341},
  year={2025},
  doi={10.1007/s10107-024-02139-3},
  publisher={Springer}
}

@inproceedings{daskalakis2021complexity,
  title={The complexity of constrained min-max optimization},
  author={Daskalakis, Constantinos and Skoulakis, Stratis and Zampetakis, Manolis},
  booktitle={Proceedings of the 53rd Annual ACM SIGACT Symposium on Theory of Computing},
  pages={1466--1478},
  year={2021}
}

@article{daskalakis2009complexity,
  title={The complexity of computing a {N}ash equilibrium},
  author={Daskalakis, Constantinos and Goldberg, Paul W and Papadimitriou, Christos H},
  journal={Communications of the ACM},
  volume={52},
  number={2},
  pages={89--97},
  year={2009},
  publisher={ACM New York, NY, USA}
}

@article{ApplebaumIK06,
  author       = {Benny Applebaum and
                  Yuval Ishai and
                  Eyal Kushilevitz},
  title        = {Cryptography in {$\mathsf{NC}^{0}$}},
  journal      = {{SIAM} J. Comput.},
  volume       = {36},
  number       = {4},
  pages        = {845--888},
  year         = {2006},
  url          = {https://doi.org/10.1137/S0097539705446950},
  doi          = {10.1137/S0097539705446950},
  bibsource    = {dblp computer science bibliography, https://dblp.org}
}

@inproceedings{SotirakiZZ18,
  author       = {Katerina Sotiraki and
                  Manolis Zampetakis and
                  Giorgos Zirdelis},
  editor       = {Mikkel Thorup},
  title        = {{PPP}-Completeness with Connections to Cryptography},
  booktitle    = {59th {IEEE} Annual Symposium on Foundations of Computer Science, {FOCS}
                  2018, Paris, France, October 7-9, 2018},
  pages        = {148--158},
  publisher    = {{IEEE} Computer Society},
  year         = {2018},
  url          = {https://doi.org/10.1109/FOCS.2018.00023},
  doi          = {10.1109/FOCS.2018.00023},
  bibsource    = {dblp computer science bibliography, https://dblp.org}
}

@inproceedings{Rubinstein16,
  author       = {Aviad Rubinstein},
  editor       = {Irit Dinur},
  title        = {Settling the Complexity of Computing Approximate Two-Player {Nash} Equilibria},
  booktitle    = {{IEEE} 57th Annual Symposium on Foundations of Computer Science, {FOCS}
                  2016, Hyatt Regency, New Brunswick, New Jersey, USA, October 9-11,
                  2016},
  pages        = {258--265},
  publisher    = {{IEEE} Computer Society},
  year         = {2016},
  url          = {https://doi.org/10.1109/FOCS.2016.35},
  doi          = {10.1109/FOCS.2016.35},
  bibsource    = {dblp computer science bibliography, https://dblp.org}
}

@article{FGHS23,
author       = {John Fearnley and
                  Paul Goldberg and
                  Alexandros Hollender and
                  Rahul Savani},
  title        = {The Complexity of Gradient Descent: {CLS} = {PPAD} {\(\cap\)} {PLS}},
  journal      = {J. {ACM}},
  volume       = {70},
  number       = {1},
  pages        = {7:1--7:74},
  year         = {2023},
  url          = {https://doi.org/10.1145/3568163},
  doi          = {10.1145/3568163},
  bibsource    = {dblp computer science bibliography, https://dblp.org}
}

@article{Morioka01,
  author       = {Tsuyoshi Morioka},
  title        = {Classification of Search Problems and Their Definability in Bounded
                  Arithmetic},
  journal      = {Electron. Colloquium Comput. Complex.},
  volume       = {{TR01-082}},
  year         = {2001},
  url          = {https://eccc.weizmann.ac.il/report/2001/082/},
  bibsource    = {dblp computer science bibliography, https://dblp.org}
}

@article{BEAME19983,
title = {The Relative Complexity of {NP} Search Problems},
journal = {Journal of Computer and System Sciences},
volume = {57},
number = {1},
pages = {3-19},
year = {1998},
issn = {0022-0000},
doi = {https://doi.org/10.1006/jcss.1998.1575},
url = {https://www.sciencedirect.com/science/article/pii/S0022000098915756},
author = {Paul Beame and Stephen Cook and Jeff Edmonds and Russell Impagliazzo and Toniann Pitassi}
}

@inproceedings{GoosKSZ20,
 author       = {Mika G{\"{o}}{\"{o}}s and
                  Pritish Kamath and
                  Katerina Sotiraki and
                  Manolis Zampetakis},
  editor       = {Shubhangi Saraf},
  title        = {On the Complexity of Modulo-$q$ Arguments and the {Chevalley-Warning}
                  Theorem},
  booktitle    = {35th Computational Complexity Conference, {CCC} 2020, Saarbr{\"{u}}cken,
                  Germany (Virtual Conference), July 28-31, 2020},
  series       = {LIPIcs},
  volume       = {169},
  pages        = {19:1--19:42},
  publisher    = {Schloss Dagstuhl - Leibniz-Zentrum f{\"{u}}r Informatik},
  year         = {2020},
  url          = {https://doi.org/10.4230/LIPIcs.CCC.2020.19},
  doi          = {10.4230/LIPICS.CCC.2020.19},
  bibsource    = {dblp computer science bibliography, https://dblp.org}
}

@article{JohnsonPY88,
  author       = {David S. Johnson and
                  Christos H. Papadimitriou and
                  Mihalis Yannakakis},
  title        = {How Easy is Local Search?},
  journal      = {J. Comput. Syst. Sci.},
  volume       = {37},
  number       = {1},
  pages        = {79--100},
  year         = {1988},
  url          = {https://doi.org/10.1016/0022-0000(88)90046-3},
  doi          = {10.1016/0022-0000(88)90046-3},
  bibsource    = {dblp computer science bibliography, https://dblp.org}
}

@article{Papadimitriou94,
  author       = {Christos H. Papadimitriou},
  title        = {On the Complexity of the Parity Argument and Other Inefficient Proofs
                  of Existence},
  journal      = {J. Comput. Syst. Sci.},
  volume       = {48},
  number       = {3},
  pages        = {498--532},
  year         = {1994},
  url          = {https://doi.org/10.1016/S0022-0000(05)80063-7},
  doi          = {10.1016/S0022-0000(05)80063-7},
  bibsource    = {dblp computer science bibliography, https://dblp.org}
}

@article{fearnley2018,
  author       = {John Fearnley and
                  Spencer Gordon and
                  Ruta Mehta and
                  Rahul Savani},
  title        = {End of Potential Line},
  journal      = {CoRR},
  volume       = {abs/1804.03450},
  year         = {2018},
  url          = {http://arxiv.org/abs/1804.03450},
  eprinttype    = {arXiv},
  eprint       = {1804.03450},
  bibsource    = {dblp computer science bibliography, https://dblp.org}
}

@inproceedings{DaskalakisP11,
  author       = {Constantinos Daskalakis and
                  Christos H. Papadimitriou},
  editor       = {Dana Randall},
  title        = {Continuous Local Search},
  booktitle    = {Proceedings of the Twenty-Second Annual {ACM-SIAM} Symposium on Discrete
                  Algorithms, {SODA} 2011, San Francisco, California, USA, January 23-25,
                  2011},
  pages        = {790--804},
  publisher    = {{SIAM}},
  year         = {2011},
  url          = {https://doi.org/10.1137/1.9781611973082.62},
  doi          = {10.1137/1.9781611973082.62},
  bibsource    = {dblp computer science bibliography, https://dblp.org}
}

@article{Jerabek16,
author       = {Emil Je{\v{r}}{\'{a}}bek},
  title        = {Integer factoring and modular square roots},
  journal      = {J. Comput. Syst. Sci.},
  volume       = {82},
  number       = {2},
  pages        = {380--394},
  year         = {2016},
  url          = {https://doi.org/10.1016/j.jcss.2015.08.001},
  doi          = {10.1016/J.JCSS.2015.08.001},
  bibsource    = {dblp computer science bibliography, https://dblp.org}
}

@inproceedings{GGNS23,
  author       = {Karthik Gajulapalli and
                  Alexander Golovnev and
                  Satyajeet Nagargoje and
                  Sidhant Saraogi},
  editor       = {Nicole Megow and
                  Adam D. Smith},
  title        = {Range Avoidance for Constant Depth Circuits: Hardness and Algorithms},
  booktitle    = {Approximation, Randomization, and Combinatorial Optimization. Algorithms
                  and Techniques, {APPROX/RANDOM} 2023, Atlanta, Georgia, USA, September
                  11-13, 2023},
  series       = {LIPIcs},
  volume       = {275},
  pages        = {65:1--65:18},
  publisher    = {Schloss Dagstuhl - Leibniz-Zentrum f{\"{u}}r Informatik},
  year         = {2023},
  url          = {https://doi.org/10.4230/LIPIcs.APPROX/RANDOM.2023.65},
  doi          = {10.4230/LIPICS.APPROX/RANDOM.2023.65},
  bibsource    = {dblp computer science bibliography, https://dblp.org}
}

@techreport{RSW22,
  author      = {Hanlin Ren and Rahul Santhanam and Zhikun Wang},
  title       = {On the Range Avoidance Problem for Circuits},
  institution = {Electronic Colloquium on Computational Complexity},
  number      = {TR22-048},
  year        = {2022},
  url         = {https://eccc.weizmann.ac.il/report/2022/048/}
}

@article{MP91,
author       = {Nimrod Megiddo and
                  Christos H. Papadimitriou},
  title        = {On Total Functions, Existence Theorems and Computational Complexity},
  journal      = {Theor. Comput. Sci.},
  volume       = {81},
  number       = {2},
  pages        = {317--324},
  year         = {1991},
  url          = {https://doi.org/10.1016/0304-3975(91)90200-L},
  doi          = {10.1016/0304-3975(91)90200-L},
  bibsource    = {dblp computer science bibliography, https://dblp.org}
}

@INPROCEEDINGS{BitanskyPR,
  author={Bitansky, Nir and Paneth, Omer and Rosen, Alon},
  booktitle={2015 IEEE 56th Annual Symposium on Foundations of Computer Science}, 
  title={On the Cryptographic Hardness of Finding a {N}ash Equilibrium}, 
  year={2015},
  volume={},
  number={},
  pages={1480-1498},
  }

@inproceedings{ChoudhuriHKPR,
author = {Choudhuri, Arka Rai and Hub\'{a}\v{c}ek, Pavel and Kamath, Chethan and Pietrzak, Krzysztof and Rosen, Alon and Rothblum, Guy N.},
title = {Finding a {N}ash equilibrium is no easier than breaking {F}iat-{S}hamir},
year = {2019},
booktitle = {Proceedings of the 51st Annual ACM SIGACT Symposium on Theory of Computing},
pages = {1103--1114},
series = {STOC 2019}
}

@InProceedings{KomargodskiNY,
author="Komargodski, Ilan
and Naor, Moni
and Yogev, Eylon",
title="Collision Resistant Hashing for Paranoids: Dealing with Multiple Collisions",
booktitle="Advances in Cryptology: EUROCRYPT 2018",
year="2018",
pages="162--194",
}

@article{Jerabek07approx,
  author  = {Emil Je{\v{r}}{\'a}bek},
  title   = {Approximate counting in bounded arithmetic},
  journal = {Journal of Symbolic Logic},
  volume  = {72},
  number  = {3},
  pages   = {959--993},
  year    = {2007}
}

@article{Jerabek07wphp,
  author  = {Emil Je{\v{r}}{\'a}bek},
  title   = {On independence of variants of the weak pigeonhole principle},
  journal = {Journal of Logic and Computation},
  volume  = {17},
  number  = {3},
  pages   = {587--604},
  year    = {2007}
}

@inproceedings{Korten22,
  author    = {Oliver Korten},
  title     = {Derandomization from Time-Space Tradeoffs},
  booktitle = {37th Computational Complexity Conference (CCC 2022)},
  series    = {LIPIcs},
  volume    = {234},
  pages     = {37:1--37:26},
  publisher = {Schloss Dagstuhl},
  year      = {2022}
}

@inproceedings{PyneRZ23,
  author    = {Edward Pyne and Ran Raz and Wei Zhan},
  title     = {Certified Hardness vs.\ Randomness for Log-Space},
  booktitle = {64th IEEE Annual Symposium on Foundations of Computer Science (FOCS 2023)},
  year      = {2023}
}

@inproceedings{LiPT24,
  author    = {Jiatu Li and Edward Pyne and Roei Tell},
  title     = {Distinguishing, Predicting, and Certifying: On the Long Reach of Partial Notions of Pseudorandomness},
  booktitle = {65th IEEE Annual Symposium on Foundations of Computer Science (FOCS 2024)},
  year      = {2024}
}

@inproceedings{CookLMP25,
  author    = {James Cook and Jiatu Li and Ian Mertz and Edward Pyne},
  title     = {The Structure of Catalytic Space: Capturing Randomness and Time via Compression},
  booktitle = {57th Annual ACM Symposium on Theory of Computing (STOC 2025)},
  year      = {2025}
}

@article{GoosHJMPRT24,
  author  = {Mika G{\"{o}}{\"{o}}s and Alexandros Hollender and Siddhartha Jain and Gilbert Maystre and William Pires and Robert Robere and Ran Tao},
  title   = {Further Collapses in {TFNP}},
  journal = {SIAM Journal on Computing},
  volume  = {53},
  number  = {3},
  pages   = {573--587},
  year    = {2024},
  doi     = {10.1137/22M1498346}
}

@inproceedings{GLW22,
  author    = {Venkatesan Guruswami and Xin Lyu and Xiuhan Wang},
  title     = {Range Avoidance for Low-Depth Circuits and Connections to Pseudorandomness},
  booktitle = {Approximation, Randomization, and Combinatorial Optimization. Algorithms and Techniques (APPROX/RANDOM 2022)},
  series    = {Leibniz International Proceedings in Informatics},
  pages     = {20:1--20:21},
  year      = {2022},
  doi       = {10.4230/LIPIcs.APPROX/RANDOM.2022.20}
}

@article{DumraufMonien13,
  author  = {Dominic Dumrauf and Burkhard Monien},
  title   = {On the {PLS}-Complexity of Maximum Constraint Assignment},
  journal = {Theoretical Computer Science},
  volume  = {469},
  pages   = {24--52},
  year    = {2013},
  doi     = {10.1016/j.tcs.2012.10.044}
}

@inproceedings{FilosRatsikasGoldberg18,
  author    = {Aris Filos-Ratsikas and Paul W. Goldberg},
  title     = {Consensus Halving Is {PPA}-Complete},
  booktitle = {Proceedings of the 50th Annual ACM SIGACT Symposium on Theory of Computing},
  pages     = {51--64},
  publisher = {ACM},
  year      = {2018},
  doi       = {10.1145/3188745.3188880}
}

@article{FearnleyGMS20,
  author  = {John Fearnley and Spencer Gordon and Ruta Mehta and Rahul Savani},
  title   = {Unique End of Potential Line},
  journal = {Journal of Computer and System Sciences},
  volume  = {114},
  pages   = {1--35},
  year    = {2020},
  doi     = {10.1016/j.jcss.2020.05.007}
}

@misc{ST26,
      title={{PLS}-complete problems with lexicographic cost functions: {Max-$k$-SAT} and Abelian Permutation Orbit Minimization}, 
      author={Dominik Scheder and Johannes Tantow},
      year={2026},
      eprint={2510.15712},
      archivePrefix={arXiv},
      primaryClass={cs.CC},
      url={https://arxiv.org/abs/2510.15712}, 
}

\appendix

\end{document}